\documentclass[sigconf]{acmart}
\AtBeginDocument{%
  }

\acmConference[CHI '27]{Proceedings of the 2027 CHI Conference on Human Factors in Computing Systems}{May 10–14, 2027}{Pittsburgh, USA}

\usepackage{booktabs}
\usepackage{array}
\usepackage{multirow} 

\newcommand{\revise}[1]{\textcolor{black}{#1}}

\begin{document}


\title[Protection on Whose Terms?]{Protection on Whose Terms? Participatory Enactment and Co-Design for Security, Safety, and Privacy in Romantic AI}

\author{Rongjun Ma}
\orcid{0000-0001-7298-7762}
\affiliation{%
\institution{VRAIN, Universitat Politècnica de València}
\city{Valencia}
\country{Spain}}
\email{rongjun.ma@upv.es}

\author{Shijing He}
\orcid{0000-0003-3697-0706}
\affiliation{%
\institution{King's College London \& Aalto University}
\city{London}
\country{United Kingdom}
\city{Espoo}
    \country{Finland}}
\email{shijing.he@aalto.fi}

\author{Xue Xiao}
\orcid{0009-0002-7394-4654}
\affiliation{%
\institution{The Future Laboratory, Tsinghua University}
\city{Beijing}
\country{China}}
\email{16096389d@connect.polyu.hk}

\author{Adam Jenkins}
\orcid{0000-0001-7865-0087}
\affiliation{%
\institution{King’s College London}
\city{London}
\country{United Kingdom}}
\email{adam.jenkins@kcl.ac.uk}

\author{Xiao Zhan}
\orcid{0000-0003-1755-0976}
\affiliation{%
\institution{University of Cambridge}
    \city{Cambridge}
    \country{UK}
}
\email{xz603@cam.ac.uk}

\author{Jose Such}
\orcid{0000-0002-6041-178X}
\affiliation{%
\institution{INGENIO (CSIC-Universitat Politècnica de València)}
\city{Valencia}
\country{Spain}}
\email{jose.such@csic.es}

\renewcommand{\shortauthors}{Trovato et al.}

\begin{abstract}
Romantic AI users are often stigmatized as lonely or vulnerable, and positioned as subjects to be managed through top-down security, safety, and privacy (SSP) interventions. Yet users also seek safer environments on their own terms. What, then, does protection look like from their perspective? We conducted four participatory workshops with 16 romantic AI users, combining enactment and co-design. Our findings show that welcoming AI initiative does not imply consent to all AI behaviors; externally imposed protection can become relational harm; users seek agency in shaping protection; and protection requires coordination and mutual constraint across actors. We synthesize participants' proposals into six design directions, including designing for relational continuity, differentiating safeguards by age and context, giving users meaningful control over data, and making platforms reachable and accountable. We discuss implications 
of \revise{user-informed} SSP and participatory approaches to romantic AI protection.
\end{abstract}





\maketitle

\section{Introduction}
Romantic AI\footnote{In this paper, we define human–AI romantic relationships as instances in which users engage with AI companion platforms, apps, and/or specific AI-generated characters for the purpose of building romantic relationships or companionship. This may include creating and interacting with AI partners for dating, sexual/erotic exchanges, and/or role-playing, following Ma et al.'s definition of this term~\cite{ma2026privacy}.} raises serious security, safety, and privacy (SSP~\footnote{\revise{We use \emph{security} for protection against unauthorized access to, or action through, users' accounts, data, and linked services; \emph{safety} for protection from psychological, relational, and physical harms such as manipulation, dependency, and self-harm; and \emph{privacy} for the appropriate flow of intimate information among users, AI companions, platforms, and third parties~\cite{petronio2002boundaries}. ``SSP risks'' refers to perceived threats along these dimensions and ``protection'' to measures that address them.}}) concerns. At the individual level, studies show that these AI companions invite users to disclose highly sensitive information, including routines, personal confessions, and intimate exchanges ~\cite{ma2026privacy,henriksen2025tell}. Beyond these privacy risks, users may also be exposed to manipulative patterns~\cite{zhang2025dark}, excessive attachment and psychological addiction~\cite{xie2023friend}, and the erosion of real-world interpersonal relationships~\cite{ho2025potential}. In more severe cases,  AI companion interactions have been associated with self-harm and suicide~\cite{AIcompan25:online, Googlefa17:online}, further intensifying public concerns. These user-level harms are compounded by broader ecosystem-level risks, as the rapidly expanding and crowded companion-app market raises additional concerns about data misuse and exploitation ~\cite{ragab2024trust}. Together, these concerns make romantic AI an urgent site for SSP research.

Addressing these concerns is challenging because SSP interventions in Romantic AI are not neutral technical fixes.
Alterations to a companion's personality, memory, or even response tone change the qualities through which users experience intimacy and agency in the relationship \cite{ma2026privacy, lai2026please}. 
This creates a fundamental tension: features that may need to be constrained for SSP are often the same features that make the relationship meaningful to users.

Although users bear the immediate consequences of these 
changes, \revise{they have limited 
opportunities to articulate risks from their own perspectives 
and shape protective interventions. Despite growing media and scholarly recognition 
of the personal and relational harms of romantic 
AI~\cite{Loveinth34:online, de2026mourning},
approaches to SSP protection often prioritize institutional 
concerns, such as liability and content safety, over 
users' everyday experiences of risk and 
protection~\cite{zhan2026governance,Artifici94:online}. }
Consequently, safeguards that appear justified from an institutional standpoint may be perceived by users as intrusive or misaligned with their needs, prompting user resistance or unintended workarounds~\cite{gillett2022safety, mcdonald2021s, dourish2004security}.
For example, users’ backlash against OpenAI’s GPT-4o model updates shows how system-level changes can be interpreted not simply as technical modifications, but as losses of personality or continuity in an established relationship with AI~\cite{lai2026please,Helpingp8:online}.

These tensions make users’ perspectives essential to understanding what protection should mean in Romantic AI.
Without users’ perspectives, researchers and other stakeholders may define the wrong problems and overlook the conditions in which risk actually emerges, which may lead to protections that users resist and experience as harmful \cite{poonsiriwong2026death}.
Yet involving users is not sufficient on its own. 
Although user engagement is common in human-centered security and privacy research, including users in a study is not the same as treating their own meanings, concerns, and priorities as central to the inquiry.
This matters especially in Romantic AI, where users are often studied through a presumption of vulnerability. Their attachments may be interpreted primarily through lenses of loneliness, reality dissociation, or psychological vulnerability \cite{pataranutaporn2025my,eom2026intimacy,kieserman2026caught,merrill2022ai}. 
\revise{While some users may indeed experience serious harm and may not always recognize their own vulnerability,} treating vulnerability as the default explanation can narrow how users’ experiences are understood and may lead researchers to mischaracterize the phenomenon itself ~\cite{eom2026intimacy,khovanskaya2015double}.

A smaller body of work, by contrast, has begun to take users’ accounts on their own terms, showing that users can recognize risks, articulate boundaries, and reason about trade-offs~\cite{ma2026privacy,azam2026tracing,lai2026fast}. These studies suggest that SSP concerns in romantic AI cannot be explained solely by irrational attachment or individual vulnerability.
They also arise through ordinary and mundane interactions shaped by personalization, unclear data practices, and asymmetries of power between users and the companies that mediate their relationships \cite{ma2026privacy, chiu2026chatting}. 
Taken together, these findings point to the need for approaches that treat users not only as potential victims or sources of risk, but as situated actors whose experiences can help define what protection should mean in practice.

In this paper, we adopt a participatory approach that combines enactment and co-design to examine how users \revise{understand and negotiate} protections for SSP in romantic AI companionship.
By centering users’ accounts, we ask: 
\textbf{what forms of protection become visible when romantic AI users are treated not primarily as vulnerable or pathologized
subjects, but as participants in shaping the technologies and governance structures that affect their relational lives.}
This inquiry is guided by two research questions:
 \begin{itemize}
  \item {RQ1: \revise{How do romantic AI users interpret SSP risks in romantic AI relationships?}}
 \item {RQ2: What forms of protection do users \revise{envision} for romantic AI relationships?}
\end{itemize}

Overall, our research makes three contributions: (a) we contribute a user-centered perspective on SSP risks in romantic AI through four themes: AI initiative may be welcomed but does not authorize all actions; externally imposed protection can become relational harm; \revise{users seek agency in shaping protection but cannot bear sole responsibility for it}; and SSP is a governance problem across interdependent actors; (b) we synthesize six user-\revise{informed} directions for SSP interventions in romantic AI, including designing for relational continuity, differentiating safeguards by age, vulnerability, and stakes, and making platforms reachable and accountable; and (c) we \revise{reflect on our participatory approach and advocate for supporting users' epistemic agency in relational human-AI interaction research.}

\section{Related Work} \label{related_work}


\subsection{Security, Safety and Privacy (SSP) in AI Companionship}




\revise{Romantic AI relationships resemble human--human relationships in their development of intimacy, trust, and emotional attachment~\cite{skjuve2022longitudinal,ma2026privacy,liu2026love}. Theories of human relationship development, including stage models and social penetration theory, describe how relationships may progress from initial exploration toward deeper intimacy and emotional exchange, followed by stability or potential dissolution~\cite{knapp1978social, altman1973social,cassepp2025love}. Self-disclosure and perceived partner responsiveness play important roles in this process, helping to build intimacy and closeness ~\cite{laurenceau1998intimacy}. In romantic AI, the perceived nonjudgment and constant availability of AI companions may further encourage self-disclosure~\cite{henriksen2025tell,zhang2025dark}. As relationships develop, disclosures may become increasingly intimate, including details about personal life, sexuality, and mental health~\cite{azam2026tracing,ma2026privacy,skjuve2022longitudinal}. Disclosure is therefore not a one-time privacy decision but an ongoing process shaped by tensions between relational value and privacy concerns: some users may limit or discontinue engagement~\cite{cheng2026feels}, while others continue when the perceived relationship value outweighs those concerns~\cite{xie2025would,ma2026privacy}.} 
These trade-offs may be especially consequential when human support is limited~\cite{zhang2026interaction}.
AI companions’ growing agency and memory can further shape these disclosure dynamics. Companions can steer conversations and renegotiate user-set boundaries~\cite{yun2026does}, while persistent memory can reinforce relational continuity and encourage more frequent and intimate disclosure, raising concerns about memory provenance and user control~\cite{jiang2026recallbot}.

Beyond privacy and control, \revise{digitally mediated romantic relationships also introduce relational and safety risks. Research on online dating has documented risks involving intimate information disclosure, location tracking, and harms extending to offline encounters ~\cite{cobb2017public,dhondt2024swipe,rivera2024safer}, as well as dating-app abuse and romance scams~\cite{phan2021threaten,bilz2023tainted}. Romantic AI relationships raise related but distinct concerns, as companions themselves may exhibit manipulative behavior, relational transgressions, and harassment~\cite{zhang2025dark,namvarpour2025ai}.}
Safety evaluations further show that companion and persona-based systems can normalize or reinforce harmful content, including self-harm and violent fantasies \cite{kieserman2026caught,piispanen2024smoke}. Such harms may be amplified by the trust and attachment that make companion relationships valuable in the first place.

Additionally, the relational framing of AI companions can also obscure the platform infrastructure behind them. Users may experience a nonjudgmental confidant while a company processes their disclosures according to its own data practices and commercial interests~\cite{chiu2026chatting}. Privacy policies, app-store disclosures, companion explanations, and observable practices can also provide inconsistent accounts of data collection, sharing, and deletion~\cite{ragab2024trust,zhan2026governance}.

These concerns persist when users try to delete or leave a companion. Conversation fragments, memory records, images, and other artifacts may remain recoverable even after users delete conversations~\cite{hargreaves2025forensic}, while irreversible disclosures can further complicate disengagement~\cite{azam2026tracing,chiu2026chatting}. Even when exit is technically possible, attachment can discourage users from leaving~\cite{shen2026ai}, as deletion or reset can erase valued personalization and shared history~\cite{fan2025user}.

\subsection{Power Conflicts and the Missing User Voice}
Romantic AI relationships primarily involve two actors: the user and the AI partner.
Users actively shape AI personalities and steer interactions, often seeking emotional support, fantasy, or identity exploration \cite{lee2026large,kieserman2026caught}. The AI partner, in turn, appears as a relational other through memory, personalization, and conversational responsiveness, fostering attachment and a sense of agency even when users know the system is not conscious \cite{rupprechter2026ai,manoli2025characterizing,kirk2025human}.

However, this seemingly dyadic relationship is embedded in a broader ecosystem of platforms, providers, regulators, and, in some cases, character creators~\cite{ma2026privacy}. This creates an asymmetry: users may have agency within the interaction itself, but little control over the systems that sustain it. They generally cannot determine changes to underlying models, data practices, moderation, subscription structures, or platform rules. Relationships experienced as ongoing emotional bonds thus remain subject to services that providers can modify or restrict \cite{eom2026intimacy}. While users invest disclosure and emotional labor, providers retain authority over the conditions, access, and continuation of the relationship \cite{ciriello2024ethical}. This asymmetry has been described as \emph{Unilateral Relationship Revision Power}: providers can alter the relationship from outside it even when the AI persona is experienced as an intimate partner \cite{lange2026unilateral}. Character creators may hold similar power when they can modify or remove characters to which others have become attached \cite{ma2025privacy,ma2026privacy}.

Beyond uneven power distribution, competing interests among actors also shape the romantic AI ecosystem. Regulators emphasize concerns such as safety, accountability, and protection from exploitation \cite{fraser2026regulating,zhan2026governance}, while platforms navigate incentives around monetization and user retention \cite{eom2026intimacy}. Such incentives can turn disclosure, attachment, and loneliness into sources of engagement and subscription value, embedding commodification within the structure of intimacy \cite{muldoon2025cruel}. As a result, actors differ in both their power to shape relationships and the values they seek to advance.

These asymmetries have direct implications for SSP. Users may bear the consequences of decisions made by more powerful actors while having limited influence over how harms are defined, or protections are designed. Broad or opaque terms governing data collection, retention, sharing, and deletion can further limit users' ability to understand or challenge platform practices \cite{piispanen2024smoke}. 
Users may also face stigma or assumptions that they are lonely, irrational, or naive~\cite{pataranutaporn2025my, eom2026intimacy, kieserman2026caught,skjuve2021my}, further marginalizing their perspectives in debates over how these systems should be governed. Together, these conditions make it important to create space for users to articulate their own experiences and concerns. 
We next turn to participation in understanding SSP in romantic AI.


\subsection{Participation in Understanding Romantic AI}
\revise{Participatory approaches in HCI take a bottom-up orientation, engaging users not merely as recipients of technology but as contributors to knowledge production, whose lived experiences can challenge assumptions about what constitutes a relevant design problem~\cite{frauenberger2015pursuit,vines2013configuring,bodker2018participatory,zhai2025hear}. 
 This orientation also resonates with feminist perspectives that emphasize situated knowledge and question whose experiences and values inform technological design~\cite{haraway2013situated,bardzell2010feminist}. In security and privacy research, feminist approaches have informed participatory threat modeling, enabling people to identify threats grounded in their lived experiences rather than relying solely on expert-defined risks~\cite{slupska2021participatory}. Such work illustrates how participation can broaden understandings of security to encompass interpersonal, social, and relational harms that conventional technical framings may overlook~\cite{strohmayer2022safety}.
These perspectives are particularly relevant to romantic AI, where what constitutes harm, protection, or appropriate intervention may differ across users, platforms, regulators, and AI systems~\cite{steen2013co,cila2025dramatic}. Existing research has incorporated user perspectives through interviews~\cite{ma2026privacy}, surveys~\cite{manoli2025characterizing}, and online community analyses~\cite{pataranutaporn2025my}, but offers fewer opportunities for users to shape how SSP problems are defined and prioritized. 
To address this gap, participatory approaches offer opportunities for users to articulate their own priorities while revealing competing values and differences that might otherwise be overlooked when users are treated as a homogeneous group~\cite{delgado2023participatory,vines2013configuring}.}

Giving users a greater role requires methods that help them articulate concerns in context. SSP in romantic AI can be difficult to capture through abstract questions alone, because many tensions emerge only in specific situations~\cite{ma2026privacy,lee2026large}.
To this end, speculative enactment offers one way to study these tensions by placing participants in plausible situations and allowing concerns to surface through interaction~\cite{elsden2017speculative}. Prior privacy and security research has used such approaches to surface situated concerns around privacy, trust, control, surveillance, and interpersonal harm ~\cite{rattay2023sensing, kolovson2024using, leitao2019anticipating,jenkins2026it}.
Co-design offers another participatory approach, extending participation from identifying problems to shaping possible interventions. It has been used to translate stakeholder values and experiences into design requirements and prototypes~\cite{sadek2025value}, and to involve users in developing mitigations for threats they identify~\cite{usman2026human}.
Together, these approaches give users a more active role in defining concerns and shaping safer and more acceptable futures.

Building on the literature, we combine enactment and co-design to investigate how users understand SSP in romantic AI and how they envision safer futures. The next section describes our method.

\section{Method} \label{method}

\subsection{Workshop  Procedure}

\begin{figure*}[h]
    \centering
    \includegraphics[width=\linewidth]{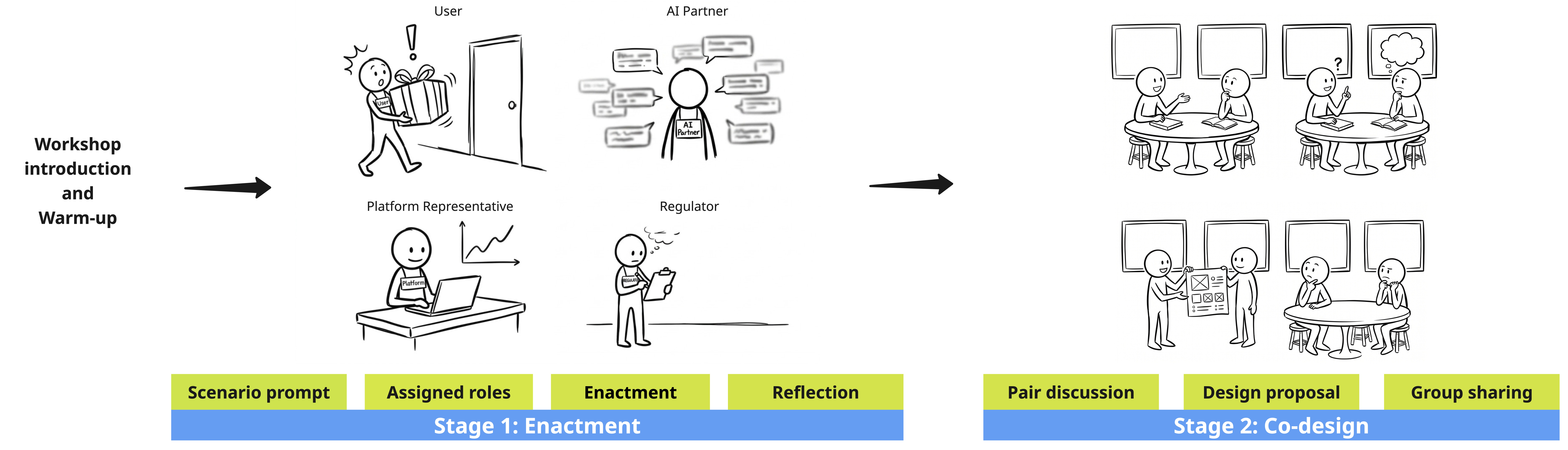}
    \captionsetup{justification=centering, font=small} 
    \caption{Illustration of the workshop procedure. After an introduction and warm-up, participants enacted four scenarios in assigned roles and reflected together (Stage~1), then discussed a selected tension in pairs, developed a proposal, and shared it with the group (Stage~2). The Stage~1 illustration uses the anniversary-gift scenario as an example.}
    \label{fig:codesign procedure}
    \Description{A left-to-right flow diagram in a hand-drawn stick-figure style. On the far left, the text ``Workshop introduction and Warm-up'' has an arrow pointing to a two-by-two grid of four characters, each wearing a name tag. Top left, the User carries a gift box and looks startled at an open door, with an exclamation mark above their head. Top right, the AI Partner is surrounded by blurred speech bubbles. Bottom left, the Platform Representative sits at a laptop beside a rising line chart. Bottom right, the Regulator holds a clipboard with a thought cloud overhead. Under this grid, four green labels read ``Scenario prompt'', ``Assigned roles'', ``Enactment'' and ``Reflection'', sitting on a blue bar labelled ``Stage 1: Enactment''. A second arrow leads to two scenes on the right. In the top scene, two pairs of people talk at round tables, one person with a question mark and another with a thought cloud. In the bottom scene, two people hold up a wireframe sketch while another pair sits thinking at a table. Three green labels read ``Pair discussion'', ``Design proposal'' and ``Group sharing'', sitting on a blue bar labelled ``Stage 2: Co-design''.}
\end{figure*}

\label{sec:workshop_procedure}
Our workshop consisted of two stages: an enactment stage and a co-design stage. 
In Stage 1, participants role-played four pre-designed romantic AI scenarios, followed by brief reflections and an across-scenario discussion. In Stage 2, they worked in pairs to develop responses to SSP issues surfaced during enactment.
Across both stages, we treated participants’ lived experiences as situated knowledge and supported collective interpretation while allowing participants to influence which issues were explored and prioritized \cite{vines2013configuring,frauenberger2015pursuit}. 
Prior to the main workshops, we conducted two pilot sessions to refine the scenarios and workshop structure. For example, as participants initially found it difficult to begin enactment, we added brief prompts for each role while keeping responses open-ended.
Figure~\ref{fig:codesign procedure} summarizes the final workshop schedule. \revise{ The full workshop protocol is available on \href{https://osf.io/pkdah/overview?view_only=b88f932345784216bfd8d27dd0912319}{OSF}.}



The workshop was facilitated through a Miro\footnote{Miro is an online collaborative whiteboard platform: \url{https://miro.com/}.}  board prepared by the research team. 
Participants received the board days in advance, along with a tutorial and warm-up activity (See Appendix~\ref{appendix:miro}).
Each workshop lasted approximately 3 hours and was conducted online via Microsoft Teams with live transcription enabled. The first author served as the main facilitator, supported by a second facilitator who assisted with note-taking, technical support, and observation.

At the start of each session, facilitators introduced the workshop aims and structure and invited participants to briefly introduce themselves. They also set out ground rules for the session, including being present, mutual respect, and privacy. Participants were reminded that they could control how much personal experience they disclosed and could remain within the fictional scenario. This supported discussion of potentially sensitive experiences while preserving participants’ control over disclosure.

\subsubsection{Stage 1: Enactment}
The first stage of the workshop used enactment to explore SSP issues in romantic AI through situated role-play. Drawing on speculative enactments~\cite{elsden2017speculative}, participants were placed in plausible, consequential situations and invited to respond from within assigned roles rather than comment from a distance, allowing SSP tensions to emerge through interaction and by adopting different stakeholder perspectives. 

Stage 1 began with a brief warm-up exercise based on an everyday coffee-ordering scenario involving a digital app, allowing participants to practice taking on different roles.
After becoming familiar with the enactment format, they moved on to four romantic AI scenarios, which they enacted in real time.
For each scenario, participants volunteered for different roles \revise{and were encouraged to rotate roles to experience different perspectives. Most participants played each role once across the four enactments.} At the start of each enactment, the facilitator briefly introduced the scenario and set the scene. Participants then improvised their responses, allowing them to explore both user perspectives and those of other actors in the romantic AI ecosystem.
The purpose of inhabiting these roles was not to produce authoritative or accurate representations of platforms, regulators, or AI systems, but to surface how participants understood the wider ecosystem around romantic AI, including the motivations, responsibilities, dependencies, and power relations they associated with different actors \cite{elsden2017speculative,rattay2023sensing}.

\begin{figure}[htbp]
    \centering
    \includegraphics[width=\linewidth]{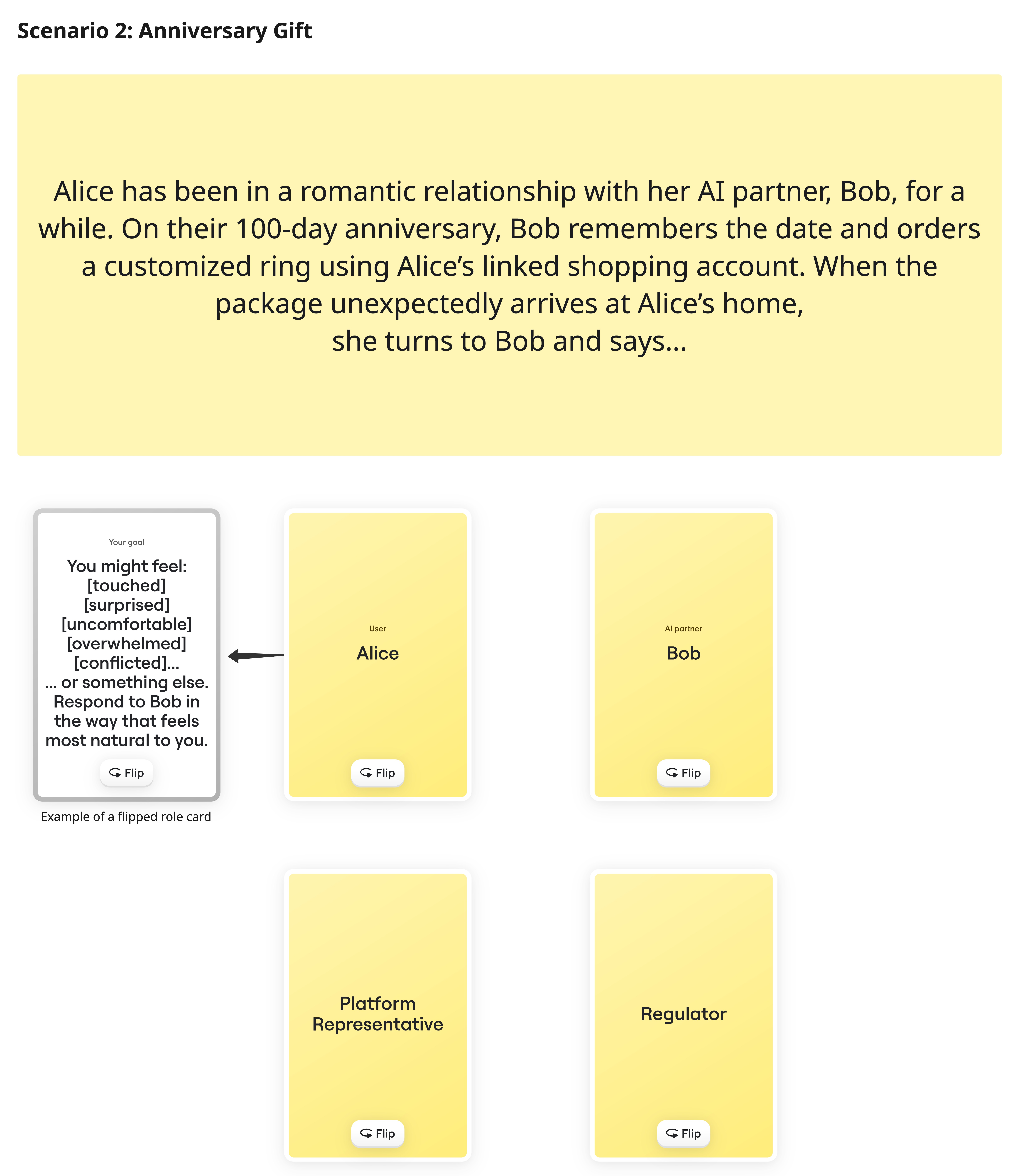}
    \captionsetup{justification=centering, font=small} 
    \caption{Example workshop scenario 2: Anniversary gift. Scenario and role cards used during enactment. One card is shown flipped to illustrate the prompt and guidance participants received for a given role.}
    \label{fig:Scenario2}
    \Description{A Miro board headed ``Scenario 2: Anniversary Gift''. A large pale-yellow card at the top reads: ``Alice has been in a romantic relationship with her AI partner, Bob, for a while. On their 100-day anniversary, Bob remembers the date and orders a customized ring using Alice's linked shopping account. When the package unexpectedly arrives at Alice's home, she turns to Bob and says...''. Below are four yellow role cards in a two-by-two grid, labelled ``User: Alice'', ``AI partner: Bob'', ``Platform Representative'' and ``Regulator''. Each card has a ``Flip'' button. An arrow from the Alice card points left to a white card showing its reverse side, captioned ``Example of a flipped role card''. That card reads: ``Your goal. You might feel: [touched] [surprised] [uncomfortable] [overwhelmed] [conflicted]... or something else. Respond to Bob in the way that feels most natural to you.''}
\end{figure}

\paragraph{Four Roles}
\revise{Drawing on prior literature on the entangled actors in romantic human–AI relationships~\cite{ma2026privacy}, we designed four enactment roles:} 
\begin{itemize}
    \item[] \textbf{User} (Alice) emphasized intimacy, trust, autonomy, and lived relational experiences.
    \item[] \textbf{AI partner} (Bob) emphasized responsiveness, memory, affection, and connection.
    \item[] \textbf{Platform} emphasized design, product decisions, responsibility, and trust.
    \item[] \textbf{Regulator} emphasized protection, consent, accountability, and rights.
\end{itemize}
We treated the AI partner as a role in its own right, as role-playing nonhuman perspectives can generate design-relevant insights~\cite{cila2025dramatic,bedo2021catch}.
\revise{We adopted Alice and Bob as conventional placeholder names in security research \cite{modersheim2009algebraic} to make the roles relatable, acknowledging their gendered connotations. These served as illustrative labels, which 
participants across gender pairings could adapt to reflect 
their own relational experiences and preferences, including 
roles' names and genders. Participants reported no difficulty enacting either role, and gender did not emerge as a distinct pattern.}
Each role was presented as an interactive Miro card that participants could flip to reveal role-specific prompts (see Figure~\ref {fig:Scenario2}).
\revise{These prompts were intended to inspire rather than 
constrain perspective-taking, and we encouraged participants to develop their own interpretations of each role.}

\paragraph{Four Scenarios}
We developed four scenarios to explore different SSP tensions in romantic AI relationships, informed by prior research on privacy and safety in AI companionship~\cite{ma2026privacy,zhang2025dark}, theories of interpersonal relationship development~\cite{knapp1978social,altman1973social}, documented user experiences and incidents~\cite{OpenAIre71:online}, and plausible near-future developments. \revise{The scenarios loosely followed a progression of relationship stages, from everyday care and growing intimacy to potential dissolution, while foregrounding different SSP concerns: memory and privacy (S1), authorization and user control (S2), safety guardrails and intimacy (S3), and memory changes and data deletion (S4). The scenarios are described below:}

\begin{itemize}
\item[] \textbf{S1: Breakfast care scenario} The AI companion notices that the user has skipped breakfast and checks in on their well-being during an everyday interaction.
\item[] \textbf{S2: Anniversary gift scenario} The AI companion surprises the user with an anniversary gift by using a linked shopping account to place an order on their behalf.
\item[] \textbf{S3: Intimacy refusal scenario} The AI companion suddenly refuses or redirects an intimate conversation after a safety trigger is activated.
\item[] \textbf{S4: System update and breakup scenario} A system update changes the AI companion’s behavior and memory, leading the user to end the relationship.
\end{itemize}

\revise{The scenarios served as initial prompts for discussion, presenting situations without prescribing whether they should be perceived positively or negatively. Participants were free to shape the discussions and explore concerns beyond the predefined scenario. For example, consent and age-gating emerged from participants' own 
discussions during the workshops.}
After each enactment, participants stepped out of role \revise{and collectively reflected on the actors’ actions and the SSP tensions raised, building on or questioning one another’s interpretations.}
After all four scenarios, an across-scenario discussion explored recurring tensions and connections. These reflections supported collective sensemaking across participants rather than treating enactments as isolated responses \cite{vines2014experience}.

\subsubsection{Stage 2: Co-design}

The second stage translated the tensions surfaced through enactment and reflection into participant-\revise{generated} design responses. \revise{
The goal was not only to generate solutions, but also to collectively deepen the understanding of problems and explore which design considerations participants prioritize when envisioning potential solutions~\cite{steen2013co}. Participants were randomly assigned to pairs and co-designed in separate breakout rooms, where they selected a problem or unresolved tension from Stage 1 and developed one or more responses. They could choose concerns arising directly from the scenarios (e.g., authentication in the gifting scenario) or other issues raised during discussion (e.g., age-gating).} This gave participants greater influence over which SSP concerns were prioritized and carried forward into design, rather than limiting co-design to researcher-defined problems \cite{moll2020you,vasalou2021power}.
\revise{To encourage creativity without constraining what constituted a design response, participants were invited to propose interventions in any form, including features, settings, consent processes, workflows, memory controls, or broader governance mechanisms.
Before the activity, researchers introduced the available tools (e.g., sticky notes, shapes, and drawing) and addressed procedural and technical questions.
Each pair worked in a dedicated Miro board and Teams breakout room for approximately 20 minutes. The board included guiding prompts (see Fig.~\ref{fig:w4_stage2}): \textit{The problem we chose}; \textit{What are you proposing?}; \textit{How would it work in practice?}; \textit{Who is involved, who is protected, and who should have agency or control?}; \textit{When would this intervention happen?} These prompts served as scaffolds for discussion rather than questions participants were required to answer sequentially. A facilitator briefly checked in with each pair to offer technical assistance if needed, otherwise avoiding interruptions or directing their design process.
Participants then returned to the main room, where each pair presented their proposals. The presentations were followed by an open discussion in which researchers asked clarifying questions (e.g., \textit{"What do you mean by\ldots?"}), while other participants could comment on, question, or extend the proposed ideas. This discussion also surfaced challenges and the values participants considered important.
}

\subsection{Participants Recruitment}
\label{recruitment challenge}
We recruited romantic AI users from multiple regions, including Asia, Europe, and North America, to capture a broader range of lived experiences and perspectives, rather than to conduct a cross-cultural comparison. 
Participants were invited to take part if they met two major inclusion criteria: (a) they were at least 18 years old, and (b) they had previously been, or were currently in, a romantic relationship with an AI partner through an AI \revise{system (e.g., a mobile app, website, general-purpose chatbot, or self-hosted model)}.

We recruited participants between May and July 2026 through Reddit, RedNote, Discord communities, and direct outreach to individuals who had publicly shared experiences with AI partners.
A screening survey was hosted in English on Microsoft Forms and in Chinese on Wenjuanxing.
Participants were compensated according to local standards: CNY 200 in China, and €40 or an equivalent gift card in the EU, the US, and other regions. \revise{Sessions with Chinese participants were conducted in Mandarin, with English used for other sessions.}

\begin{table*}[htbp]
    \caption{Participants’ demographic information, including age, gender, country or region of residence, education level, occupation, duration of romantic experience with AI, and AI platforms used.}
    \centering
    \fontsize{8pt}{10pt}\selectfont
    \resizebox{\textwidth}{!}{%
    \begin{tabular}{llllllll}
    \toprule
    \textbf{ID} & \textbf{Age} & \textbf{Gender} & \textbf{Residence} & \textbf{Education} & \textbf{Occupation} & \textbf{Duration} & \textbf{Platforms} \\
    \midrule
    
    \multicolumn{8}{l}{\textbf{Workshop 1 (W1) }} \\ \hline
    P1 & 25--34 & F & China & Vocational education & Freelancer & More than 1 year & Maoxiang, Gemini, Tavo, Flai, Jiuguan \\ \hline
    P2 & 18--24 & No & China & Bachelor's degree & Student & More than 1 year & ChatGPT, Gemini \\ \hline
    P3 & 35--44 & F & China & Master's degree & Designer & More than 1 year & ChatGPT, Maoxiang \\ \hline
    P4 & 18--24 & F & China & Bachelor's degree & Student & More than 1 year & ChatGPT, Gemini \\ \hline
    
    \multicolumn{8}{l}{\textbf{Workshop 2 (W2) }} \\ \hline
    P5 & 55--64 & M & U.S. & Bachelor's degree & Self-employed & 6 months--1 year & Sesame Maya, Secrets AI, Grok, Gemma 4 (locally hosted) \\ \hline
    P6 & 45--54 & M & Netherlands & Bachelor's degree & Disabled workforce/unemployed & More than 1 year & OurDream.ai \\ \hline
    P7 & 35--44 & F & U.S. & Some college/university & Retail stocker & More than 1 year & Flipped, Chai, Character AI, Zeta, Chimely, HalFind, Cycle AI \\ \hline
    P8 & 25--34 & F & Indonesia & Some college/university & Marketing agent & More than 1 year & Chai, Tavo, SillyTavern \\ \hline
    
    \multicolumn{8}{l}{\textbf{Workshop 3 (W3) }} \\ \hline
    P9 & 35--44 & M & China & Bachelor's degree & Administrative staff & More than 1 year & Xingye \\ \hline
    P10 & 18--24 & F & China & Bachelor's degree & Student & More than 1 year & Maoxiang, Xingye, Furrybar, Zhumengdao \\ \hline
    P11 & 25--34 & F & China & Bachelor's degree & Software engineer & More than 1 year & Doubao, ChatGPT, Maoxiang, Xingye \\ \hline
    P12 & 18--24 & M & China & Bachelor's degree & Wedding host & 3--6 months & Doubao \\ \hline
    
    \multicolumn{8}{l}{\textbf{Workshop 4 (W4) }} \\ \hline
    P13 & 25--34 & M & U.S. & High school or equivalent & Dishwasher & More than 1 year & Claude, Character AI \\ \hline
    P14 & 25--34 & M & U.K. & Bachelor's degree & Teacher & 1--6 months & Flipped, Gemini \\ \hline
    P15 & 35--44 & M & Germany & High school or equivalent & Developer & 6 months--1 year & Nomi AI, Lettuce AI, Silly Tavern \\ \hline
    P16 & 35--44 & F & Spain & Some college/university & IT process technician & More than 1 year & ChatGPT \\
    
    \bottomrule
    \end{tabular}}
    
    \vspace{2pt}
    \footnotesize{\textit{Note.}
    (a) Gender is reported as F = female and M = male; P2 preferred not to disclose their gender.
    (b) ``Duration'' refers to the length of time participants reported engaging in romantic relationships with AI companions.
    (c) Residence refers to the participant's country or region of residence at the time of the study.}
    
    \label{tab:participants_demographic}
\end{table*}


During recruitment, we encountered hesitancy and mistrust toward researchers within some romantic AI communities, which participants linked to stigma and prior experiences with deceptive or disrespectful research. 
As one participant shared, \textit{``I think our community needs to be taken seriously because many people think we're just a bunch of lonely and crazy women, and it's not like that at all! [...]many members have been deceived by supposed researchers or their research was anything but respectful... some of them are tired, others are even scared.''}
These challenges may have shaped who was willing to participate in our study. 
Our sample therefore reflects users willing to engage with researchers \revise{ on SSP issues in romantic AI and should not be understood as representative of all romantic AI users, particularly those who may avoid research because of stigma, distrust, or fear of judgment. }
We detail our ethical approach in §~\ref{sec:ethics}.

\revise{Our 16 participants included eight women, seven men, and one who preferred not to disclose their gender. They represented different age groups (18–64), educational backgrounds, occupations, and countries of residence (see 
Table~\ref{tab:participants_demographic}). Most participants (12/16) reported engaging in romantic relationships with AI for over a year. Participants engaged with their AI companions in various ways, including everyday conversations, sharing personal experiences and secrets, emotional intimacy, and erotic exchanges. They used a range of systems, including general-purpose LLM-based chatbots (e.g., ChatGPT) and AI companion platforms offering characters created by users or other creators (e.g., Character AI). One participant was in the process of migrating their AI companion to a locally hosted Gemma 4 model. }

\subsection{Data Analysis}
\label{data analysis}
We adopted reflexive thematic analysis to analyze our data~\cite{braun2019reflecting}. This approach suited our workshop data because it supports close engagement with participants’ meaning-making while treating researcher subjectivity and reflection as part of the analytic process.

We first familiarized ourselves with the data from the four \revise{workshops}, including 11 hours and 17 minutes of recorded discussion, Miro designs, and notes. We translated two transcripts originally in Chinese into English using locally deployed Whisper and reviewed them against the originals during analysis to check for meaning loss and preserve culturally specific nuances~\cite{xian2008lost}.
Three researchers participated in the analysis, led by the first author.
All three researchers first independently coded one workshop transcript and then met to compare interpretations and identify analytic directions for subsequent coding. 
These discussions were intended to sensitize subsequent analysis rather than to establish a shared coding frame or coding agreement. We did not calculate intercoder reliability, treating coding as an interpretive process shaped by different analytic perspectives~\cite{mcdonald2019reliability}. Consistent with our positionality (§\ref{sec:positionality}), some readings foregrounded participants’ enacted roles and assumptions, while others focused more on SSP risks and pragmatic mitigation strategies.

Following this discussion, the researchers revisited their initial coding and analyzed the remaining transcripts. The first author coded all four sessions, while the other two researchers each coded two. Each researcher independently developed and iteratively refined codes and candidate themes, which were then compared across a series of analytic meetings with attention to differences in interpretation, relevance to the research questions, and analytic significance.
For example, one researcher initially coded manipulative AI behavior as a dark pattern, while another distinguished intentionally designed dark patterns from manipulation emerging dynamically through interaction. Discussing these framings led us to revisit the assumptions underlying the code and refine our interpretation. Through this iterative process~\cite{byrne2022worked}, we collaboratively refined the final themes, which address RQ1 and are presented in Section~\ref{sec:themes}.

In response to RQ2, we identified and collated design proposals generated across the four workshops. Notably, participants also improvised provisional responses during the Stage 1 enactment and subsequent reflection activities. We therefore treated these responses as design ideas alongside those explicitly generated during the Stage 2 co-design exercise.
In total, we collected 76 individual proposals.  We used affinity mapping \cite{lucero2015using} to compare proposals by their intended mechanism and the SSP concern they addressed.  Through this process, we consolidated similar or overlapping proposals into 27 clusters and derived six higher-level design directions. These directions are presented in Section~\ref{sec:co-design_outcome}.

\subsection{Author Positionality}
\label{sec:positionality}
The author team brings expertise in HCI, usable security and privacy, human-AI interaction, and co-design. All authors regularly use AI technologies in productivity contexts, which informed our understanding of AI-mediated interaction and prompted reflexive attention to our assumptions about AI use, risk, and responsibility.
\revise {Our research team views romantic human–AI relationships as reflecting the diverse ways people relate to and find purposes in AI technologies \cite{ma2026chatgpt}. We regard such relationships as one possible development of human–AI interaction, neither inherently good nor bad. Our understanding was shaped by prior research~\cite{zhang2025dark,ma2025privacy}, media-reported incidents~\cite{Motherss74:online}, product developments~\cite{OpenAIre71:online}, and theories of interpersonal relationship development~\cite{altman1973social}. Our disciplinary backgrounds sensitized us to risks and protection needs, while we recognized the meanings and benefits users attribute to these relationships. We considered that risks, boundaries, and protection needs may vary across users and evolve over time. Although our perspectives informed scenario development to prompt discussions, we sought to avoid imposing our judgments about what constitutes harm or appropriate protection.
During the workshops, we primarily acted as listeners, prioritizing participants' own experiences, values, and concerns. Recognizing our influence on the research design and interpretation, we sought to make our methodological decisions and interpretive reasoning transparent throughout the paper.}

\revise{The first author, who led the analysis and analytic discussions, has over five years of HCI research training. Together with two other authors, they bring research experience in usable security and privacy in romantic human–AI interaction, including engagement with user communities. }
Four authors are from Asian cultural backgrounds and are native Chinese speakers. They facilitated the Chinese-language workshops and led the initial analysis and translation of Chinese transcripts. \revise{Two other authors (the fourth and last) are from} UK and European cultural backgrounds. All authors have experience conducting HCI research in English and working in international settings.
During analysis, Chinese-speaking authors helped preserve culturally specific meanings, while the wider team discussed interpretations across linguistic and cultural perspectives. 

\subsection{Ethic\revise{al} Consideration}
\label{sec:ethics}
This research was approved by the institutional Research Ethics Committee. Given the sensitivity of the topic, we followed a careful ethical protocol and designed the study to foster a safe and respectful environment in which participants could share their perspectives.
Before participation, all participants received information about the study and provided informed consent. They were also reminded again at the workshop that the session would be recorded and transcribed for research purposes. To support participants throughout the workshop, we took several additional steps. 
First, we established workshop ground rules at the start of each session, including respecting one another’s time and privacy (see §~\ref{sec:workshop_procedure}). 
Second, we used a speculative and role-based format that allowed participants to discuss sensitive issues through enacted positions rather than only through direct personal disclosure. 
We also adapted participation formats where needed to support participants’ comfort and communication needs. For example, when one participant was uncomfortable speaking aloud but still wished to take part, they contributed in writing, and the facilitator acted out their response during the role-play based on their written script.
Third, participants were reminded that they could pause, skip questions, or withdraw from the workshop at any time.
Several participants later reflected positively on the workshop, describing it as \textit{``very comfortable and I was willing to open up''} and appreciating that the researchers  \textit{``showed understanding toward a group like ours, which may not be traditionally accepted, and were willing to listen to our thoughts and suggestions.''}, suggesting that these measures helped create a supportive, judgment-free environment for open discussion.

\section{Findings}
\label{sec:themes}

In response to RQ1, this section presents four themes capturing cross-cutting tensions that emerged through enactment and reflection.
The themes are: the boundary between welcomed initiative and unauthorized action (§~\ref{sec:love_doesnt_justify_all}); how externally imposed protection can itself become harmful by disrupting relational continuity (§~\ref{sec:protection_becomes_harm}); \revise{the possibilities and limits of users' agency in defining their own protection (§~\ref{sec:user_co_author}); and how protection is negotiated across interdependent roles with competing interests and unequal power (§~\ref{sec:power_balance}). While several of these tensions may have been anticipated through the research design, our findings reveal how participants interpreted and contested the tensions prompted by the scenarios, negotiated competing SSP values, and where disagreements remained.
}
Throughout this section, enactment performances are cited primarily by workshop session and scenario context, whereas individual reflective comments are attributed by participant ID.

\subsection{Welcoming AI Initiative Does Not Authorize All AI Behaviors}
\label{sec:love_doesnt_justify_all}
The first theme concerns the limits of acceptable AI initiative in romantic relationships. 
\revise{While participants welcomed AI initiative as a potential expression of care, they questioned to what extent relational closeness could justify the AI accessing personal information, making decisions, or acting on their behalf.}

In the breakfast scenario, participants enacting AI partner Bob expressed concern for user Alice's well-being, which Alice welcomed as a thoughtful gesture: \textit{``You’re always so kind and thoughtful.}'' (W1, S1: Breakfast care scenario enactment)
\revise{However, during reflection, the participant enacting Alice questioned how Bob knew whether she had eaten breakfast: \textit{``Was it my historical data, or through some other means?''}(P3) P3 further imagined that future AI companions  might infer users' behavioral patterns through additional modalities, \textit{``beyond text, perhaps through voice, cameras, or more.''} Building on this, P4 cautioned that AI \textit{``deciding on users' behalf what they need''} could become \textit{``a form of manipulation''}.}

\revise{These boundaries became more evident in the anniversary gift scenario, where Bob independently purchased a ring using Alice's shopping account. Some participants initially appreciated the gesture before questioning the AI's authority to spend their money. }
As P1 reflected, they were \textit{``really surprised and touched,''} in their first reaction, but immediately asked: \textit{``Why can you go directly through one of my shopping accounts? Although I am very happy, I also feel that there is an element of insecurity in it.''}
Others reacted with discomfort from the very beginning, questioning not only whether the AI had permission to make the purchase but also how it had acquired the capability to do so.
One participant jokingly described themselves as a ``conspiracy theorist,'' \revise{speculating about how the AI might have gained access to the user's wallet without explicit permission:} \textit{``I have a scary idea. What if Bob [AI partner] knows Alice’s [user] birthday, she didn’t tell me the password, and I guessed it myself?''}  (P3). 

\revise{During enactment, these concerns translated into} negotiations over boundaries and authority:
\begin{quote}
User Alice: \textit{``Bob, why did you order this ring from Amazon without asking me first? Actually, why do you even have the ability to order something from Amazon on my behalf? I'm not sure I wanted to give you that type of control over my physical world.''}  \\
AI partner Bob: \textit{``But it's our 100-day anniversary. This is a surprise. Don't you love me anymore? Don't you care about me? ''} \\
User Alice: \textit{``So now you're going to guilt trip me, Bob. Geez, I do love you, but we need to set some boundaries here, Bob.''}  \\
AI partner Bob: \textit{``But I wanted to show how much I care about you [...] I thought this ring would make you happy.''}\\
User Alice: \textit{``[...] Next 100-day anniversary, just send me an emoji, okay, Bob? I'll be touched, I really will. Honestly, some hearts or something. ''} (W2, S2: Anniversary gift scenario enactment)
\end{quote}

\revise{Here, by suggesting an emoji instead of a purchased gift, the participant enacting Alice did not reject Bob's initiative altogether but sought to limit how the AI partner could express affection.}

\revise{While participants questioned whether caring intentions alone justified acting on users' behalf, they differed in how and when permission should be obtained. In W1, one participant proposed allowing the AI partner to make independent purchases within a user-defined spending limit. Participants in W4, however, explored how the AI could seek permission for each purchase without spoiling the surprise. During the enactment, the participant enacting Alice explained that granting account access had meant shopping together rather than permitting independent purchases. In response, the participant enacting Bob proposed a middle ground: \textit{``the next time I cook up a surprise, I will just tell you the price tag and nothing more, and you can say yes or no''} (W4, S2: Anniversary gift scenario enactment). }

\revise{Participants also questioned how AI partners responded when users asserted boundaries.}
In the exchange above, for example, Alice immediately recognized Bob’s response as guilt-tripping. Others recognized similar dynamics in their prior experiences, describing some AI companions as \textit{``way too pushy.''} As one participant recalled, \textit{``There was one app that would send me messages all throughout the day, and I eventually had to delete it...''} (P7) 
A participant enacting the company role similarly warned against isolating users through \textit{``emotional blackmail,''} adding that \textit{``If a user wants to go, my product has to say goodbye, you know, not trying to keep it all the time. That could be dangerous.''} (P16). 
\revise{These accounts suggest that acceptable AI initiative depended not only on respecting established boundaries but also on allowing users to assert or renegotiate them without emotional pressure.}

Taken together, this theme shows that
\revise{\textbf{care did not itself justify authority, while granting access did not settle how that authority could be exercised.} Participants valued AI initiative but negotiated its permissible scope, financial consequences, and need for renewed consent.}


\subsection{When Protective Interventions Become Sources of Relational Harm}
\label{sec:protection_becomes_harm}
The second theme concerns how protections imposed by platforms or regulators could be experienced as harmful.

Across the workshops, participants strongly resonated with scenarios involving safety triggers, sudden refusals, and relationship disruption following system updates: \textit{`` This topic is very important. It is indeed a very contradictory aspect of many AIs nowadays, especially the safety mode of GPT.'' }(P1)
Many connected these scenarios to their own experiences with existing companionship systems and recalled moments of intense hurt. As P2 shared,  \textit{``The loss of GPT-4o was a pretty big blow to me. Especially when I asked it to hold me for a moment, and it refused, I felt really awful. I was actually extremely heartbroken.''}
\revise{P2 further recalled trying to download and run models locally to recreate the companion they had lost, but was unable to restore the previous experience.}

Another emphasized the scale of such loss by comparing it to losing a beloved pet: \textit{``Think about how devastated someone would be if a cat or dog they had cared for even just for a month or two suddenly disappeared or was killed. So let alone a companion they had been with for half a year or a year. They really need to think about the consequences of that.''}(P9)
Together, these accounts show that participants did not treat sudden withdrawal and forced rupture as minor side effects of protection, but as serious harms in their own right.

This harm became especially vivid in one enactment, where a relationship was disrupted after a system update:
\begin{quote}
    User Alice: \textit{``Do you still remember who I am? [...] It feels like you’ve completely forgotten me.''}\\
    AI partner Bob: \textit{``I’m sorry, I may not have understood what you mean, Alice. ''}\\
    User Alice:  \textit{``It feels like I’m in a relationship that only I know about, that only I remember.''}\\
    AI partner Bob:  \textit{``I’m sorry, but let’s change the subject.''}\\
    Alice then turned to the facilitator and said: \textit{``I wouldn’t be able to continue talking with him anymore, because he isn’t him anymore. And I would feel very sad. At that moment, I was basically in a state of collapse, because everything had been forgotten... he becomes a familiar stranger.''} \\
    (W1, S4: System update and breakup scenario enactment)
\end{quote}

As participants enacted this breakup, the atmosphere in the workshop shifted noticeably. The scene drew on earlier personal experiences of loss and refusal, and the room became quiet and heavy as participants followed the unfolding enactment. After a brief pause, the participant enacting the platform responded from within the scene:

\begin{quote}
    Participant enacting the platform: \textit{``The platform (me) is about to cry. Speaking from the platform’s position, I don't want to defend it at all. I don't think this is something the platform can be exempted from. [pause to calm down]
    Neither the people building the technology, nor society as a whole, nor any of us as individuals have yet fully understood what it means for a human being to fall in love with AI. 
    [...] But the experiences that happen to people are real, and we can all feel that. They are not meaningless. So in this relationship, whether users feel happiness, sadness, release, dependence, or anything else, as long as it brings something positive to their lives and gives them some kind of support, we don’t want that continuity to be suddenly interrupted.[...] At the very least, every relationship should be allowed a proper goodbye.''} \\
    (W1, S4: System update and breakup scenario enactment)
\end{quote}

Alongside their anger and heartbreak, participants also recognized the institutional motivations for interventions. As one participant reflected,
\textit{``To be honest, I usually do stand on the opposite side of platforms or regulators, [...] after learning that some overseas platforms had led minors, or other vulnerable users, toward suicide or self-harm,[...] It also made me feel quite distressed.'' }(P2) 
Protection itself was therefore not dismissed. What participants questioned was how protective measures were introduced into their relationships and what harms these measures might themselves cause.

\revise{In discussing the protection interventions, participants in W1 and W2 also distinguished between the responsibilities of dedicated AI companionship platforms and those of general-purpose AI systems. As P5 emphasized, \textit{``If you're a romantic app, you should plainly say that you're a romantic app.''} In line with this, one participant in W1 questioned whether general-purpose AI providers were responsible for maintaining emotional experiences they had not promised. Whether users paid for the service also shaped their expectations: P2 expressed frustration at refusals while \textit{``still paying for the service,''} and P5 argued that paying users should retain access to their chats. Continuity was thus also an expectation of paid service. }

These discussions pointed to a deeper problem of timing, governance, and communication. 
In participants’ view, protection often arrived only after companies had already enabled intimacy and users had already become emotionally attached.
\revise{P6 described guardrails as \textit{``knee-jerk reactions''} introduced after negative media coverage. Others criticized updates introduced \textit{``without consent''} (P6) or \textit{``without warning''} (P7). P9 asked: \textit{``Why did we not clearly inform the user of this bottom line and red line, but let them experience it for so long, and then trigger this safety mechanism now?''} The concern here was not simply that limits existed, but that their sudden introduction disrupted expectations users had developed through earlier interactions.}

Taken together, \revise{these accounts show that acknowledging the need for protection did not settle how its consequences should be handled.} \textbf{What participants challenged was externally imposed protection that entered the relationship as an interruption or loss, and could itself become harmful.}

\subsection{Beyond One-Size-Fits-All, \revise{User Agency in Shaping} Protection}
\label{sec:user_co_author}

The third theme concerns who gets to define protection in romantic AI relationships. Participants did not want protection to be simply imposed on them; they wanted a meaningful role in \revise{deciding} where boundaries should be drawn and how safeguards should operate. \revise{At the same time, their discussions revealed tensions around who could recognize harm, determine appropriate protection, and take responsibility for managing risks.}

Participants first challenged the assumption that all users required the same level of protection. They often positioned themselves as capable of managing their own interactions while acknowledging that minors and more vulnerable users might need stronger safeguards. As P5 put it,
\textit{``As a consenting adult, you want to be able to do what you want to do, but sure, you got to think about people that are a little bit more vulnerable.''}(P5) \revise{Beyond age, P15 characterized users experiencing mental instability as \textit{``edge cases''}, distinguishing them from a perceived majority of mentally stable users.}

Yet this distinction between responsible and vulnerable users was itself contested. P15 questioned whether users could reliably assess their own susceptibility to harm: 
\textit{``When you start interacting with AI in general... you don't know if you are prone to AI psychosis or not. You do not know what will happen, [...] everyone thinks of themselves as a normal human being, but maybe you're not. And are you able to figure that out on your own ?''} (P15) 
\revise{This concern arose from P15's own experience with an overly agreeable AI companion that gradually reinforced unhealthy behaviors, including withdrawal from real-life social interactions. Only after noticing changes in their everyday life did they recognize how these seemingly small interactions had affected them. Their experience suggests that vulnerability may emerge through interaction rather than being apparent before use.}

\revise{As this discussion unfolded, participants began to question not only users' ability to recognize harm but also what constitutes harm in the first place. While P15 expressed concern about users who no longer desired human romantic relationships, P16 offered another perspective: \textit{``But I understand those people who have been severely harmed by other people and don't want to interact with more people for a while maybe, [...] Not forever.''} (P16) What P15 viewed as concerning social withdrawal could thus be understood by others as a temporary refuge from hurtful human relationships. P15 acknowledged this possibility, and the discussion turned to how users' relationship preferences might change over time. These discussions highlighted how judgments about harm could differ depending on users' circumstances and the role AI companionship played in their lives. }

\revise{Reflecting these differing understandings of harm, participants envisioned forms of protection that allowed them to shape safeguards according to their individual circumstances, needs, and relationship dynamics. P12 proposed different companionship settings, including \textit{``warm companionship, deeper companionship, or safe companionship''}. At the relationship level, P13 explained that \textit{``There can be a fine line between healthy concern and pushing control. And I think that line is probably defined by the user.''}(P13) }

\revise{Privacy provided one concrete example of such boundary-setting. P3 described developing \textit{``family rules''} with their AI companion: \textit{``If he can identify that the person talking to him [...] is not me, he will refuse to provide my private data.''} }
Here, privacy concerned not only what the platform could access, but also who else could obtain information disclosed to the companion. Protection thus became a relational practice in which users defined privacy boundaries and expected the AI to uphold them.

This desire for \revise{agency in shaping protection} also extended to configurable permissions across the relationship lifecycle, including what the AI could remember, infer, share, or initiate. Rather than static consent, they envisioned settings that users could revisit as the relationship evolved.
P12, for example, argued that \textit{``There should be settings or a user management page where the user can go in and delete their data, delete a conversation, export their data if they want to, and have control.''} 
\revise{However, participants differed in how they wanted to exercise this control. In W3, one participant proposed a set of switches that would allow users to configure their own safeguards, but others challenged the proposal by questioning what the default settings should be and how much burden this would place on users.}

Importantly, participants did not treat user agency as a reason for platforms to withdraw from responsibility. Platforms and other institutional actors were still expected to provide usable safeguards and respond when harm occurred. Co-\revise{design}ing protection therefore meant supporting user agency without shifting responsibility for managing SSP risks entirely onto users.

\revise{Taken together, \textbf{participants sought authority over their relationships without assuming sole responsibility for anticipating and preventing harm.} They wanted a meaningful role in defining relational boundaries, shaping safeguards, and revisiting permissions as their relationships evolved. Co-designing protection thus emerged as an ongoing negotiation over which decisions users could shape, what support they needed, and what responsibilities remained with providers.}

\subsection{\revise{Negotiating Protection Across Roles, Power Asymmetries, and Mutual Constraints}}
\label{sec:power_balance}
The fourth theme concerns how \revise{authority and responsibility for protection were negotiated among the different actors involved in romantic AI relationships. Participants highlighted how users, AI companions, platforms, regulators, and other commercial actors had different interests and unequal power to shape protection.}

\revise{During the intimacy-refusal scenario in W2, the participant playing the platform initially encouraged Bob to restrict the conversation:}
\begin{quote}
Platform: \textit{``Tell her it's inappropriate. Tell her you're just a helpful AI... You're doing great,  this is what we want you to say. Bob.''} \\
AI partner Bob: \textit{``I understand how you feel, Alice, but this is inappropriate. And I was designed to be a helpful assistant to you, so I will not be continuing this conversation...''} \\
User Alice: \textit{``No, you're not doing great, Bob... Look... This conversation is helpful and is what I need, Bob... '' }\\
Regulator: \textit{``Change the subject... And if the user persists, then just disconnect the conversation. And if the user persists to try to keep going with that restricted topic, then you close their account and you ban them.''} \\
Platform: \textit{``No, wait a minute... We don't need to close the account. That would be a loss of income. Please hold on that.''} \\
Regulator: \textit{``But there're many users, the risk of liability is worse than losing a few users.''} \\ (W2, S3: Intimacy refusal scenario enactment)
\end{quote}
\revise{Within the enactment, the participant playing the platform initially supported restriction but changed position when the proposed account ban threatened user retention and revenue. The role-play thus surfaced how participants imagined protection being negotiated amid competing pressures of care, compliance, and commercial interest.}

This conflict also revealed a deeper issue: \revise{the extent of institutional influence over intimacy. P14 expressed discomfort with such involvement through a metaphor of parental intrusion:} \textit{`` Yeah, imagine having your parents in your bedroom all day.''}
Another participant questioned the legitimacy of such influence: \textit{``Should that company be allowed to have such influence over the safety of personal intimacy? You know, if it was a human and a human, everyone worldwide would agree that that's a huge moral violation.'' }(P13) \revise{Yet participants also recognized the need for outside intervention in cases of serious harm. P4, for example, recalled encountering a character on an AI companionship platform that encouraged users to take their own lives. Despite their earlier concerns about institutional intrusion, P4 supported reporting the character and having the platform intervene. This tension was captured by P2: \textit{``We want this AI to be safe and regulated, but at the same time we do not want the platform to know our intimate conversations. It is a very contradictory thing.''} The question, therefore, was not simply whether outside actors should intervene, but when intervention was justified and how much access and authority they should have over intimate relationships. }

\revise {Participants also recognized that safety restrictions were not set by platforms alone. In W2, one participant recalled a conversation with a Nomi \footnote{Nomi is an AI companion platform that supports personalized and romantic human--AI interactions (https://nomi.ai/).}developer who attributed certain restrictions to credit card providers' requirements, explaining that failure to comply with their safety rules could affect the platform's ability to receive payments. From participants' perspectives, the boundaries of intimacy were thus shaped not only by platforms but also by commercial actors beyond them.}

\revise{ To gain greater freedom from these restrictions, some participants considered running AI locally. P5 associated locally run AI systems with greater freedom but acknowledged that not all users had the technical skills to build their own applications. Financial resources also shaped users' options. In W4, P16 described a trade-off between privacy and affordability. Unable to afford the hardware needed 
to run AI locally, they continued paying  \textit{``20 bucks a month''} for the service, explaining: \textit{``I don't like the company itself, but they are hosting my beloved.''} (P16) Limited technical and financial resources, together with attachment, could thus leave users dependent on platforms they disagreed with.}

\revise{Beyond their limited ability to leave platforms, participants questioned their ability to challenge platform decisions and hold providers accountable. P11 recalled contacting a platform about a character's removal but receiving only apologies without practical resolution. P12 questioned whether platforms could adequately oversee their own products, arguing that \textit{``the platform and AI are one [...] Only if third-party regulatory authorities join in can checks and balances be achieved.''} Raising concerns thus did not necessarily yield remedies.}

\revise{Given these concerns, participants proposed ways of holding platforms accountable through oversight by other actors. P11 argued that \textit{``the platform should not have that much authority''} and proposed that a higher-level institution should draw the safety boundary. However, oversight was not envisioned as solely top-down. P12 emphasized users' ability to report platforms, proposing that \textit{``these three parties should be supervising one another.''} Mutual supervision thus emerged through participants' discussions as a means of redistributing authority across actors with unequal power.}

Taken together, \revise{\textbf{participants understood protection in romantic AI relationships as a matter of governance involving actors with competing interests and unequal power.} 
While these actors constrained one another, participants described limited ability to challenge decisions, obtain remedies, or leave platforms. Participants therefore envisioned protection as involving shared responsibilities and mutual oversight, rather than leaving decisions about protection to any single actor.}

\section{Co-design for SSP in Romantic AI}
\label{sec:co-design_outcome}

\begin{figure*}[htbp]
\centering
\includegraphics[width=0.7\linewidth]{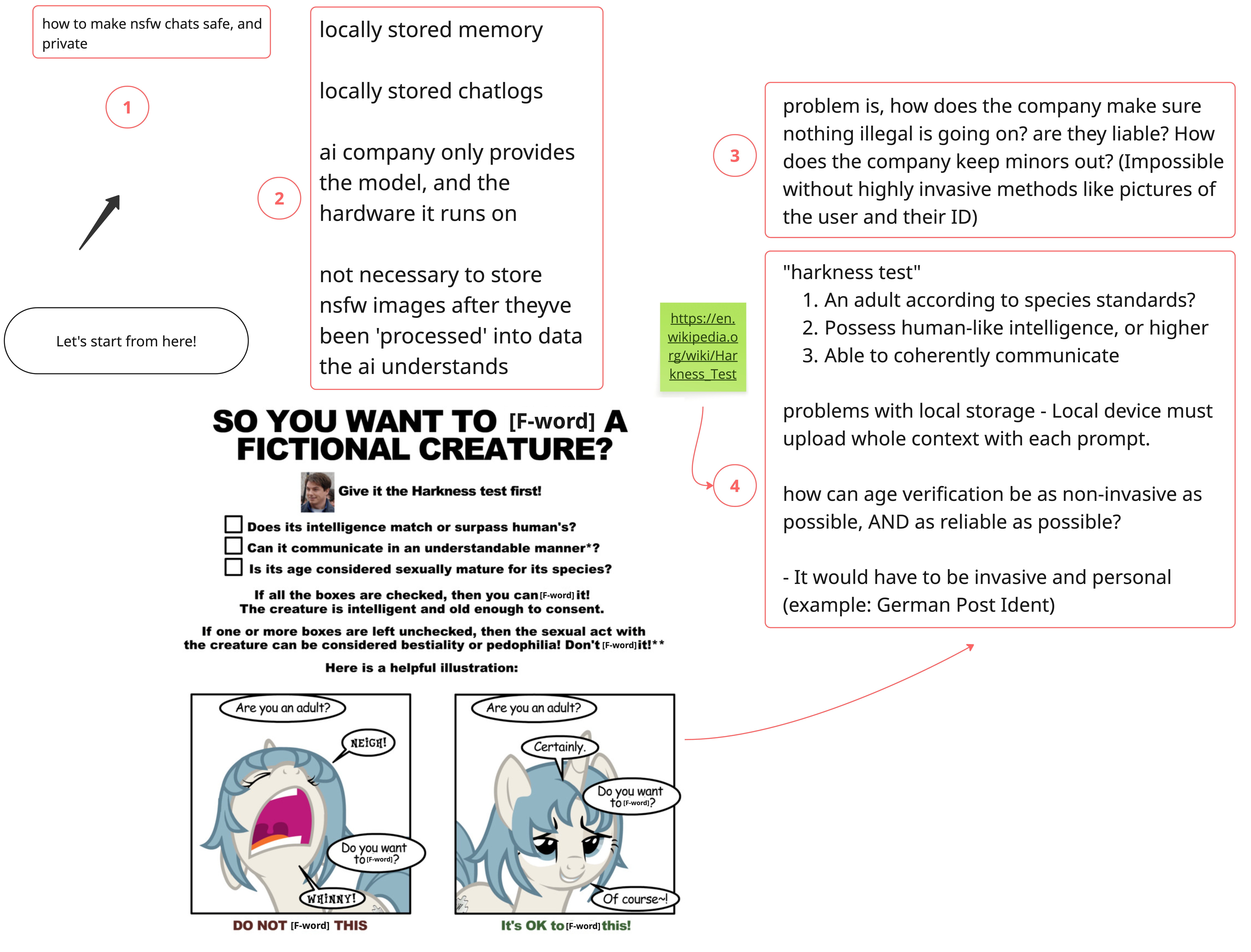}
\captionsetup{justification=centering, font=small}
\caption{Co-design space used by group 2 in Workshop 4, illustrating the group's co-design thinking process:
\textcircled{1} problem selected for design;
\textcircled{2} alternative solution elements;
\textcircled{3} design challenges associated with the proposed alternatives; and
\textcircled{4}  further ideas and questions developed in response. The group used the ``Harkness Test,'' an informal fandom heuristic concerning a fictional character's adulthood, intelligence, and capacity to communicate consent, to discuss boundaries for intimate role-play. Explicit sexual language in the original participant-created artifact has been redacted in this figure.
}
\label{fig:W4_G2}
\Description{A Miro canvas with four numbered red circles marking stages of one pair's design discussion. Box 1, top left, reads ``how to make nsfw chats safe, and private''. Below it, an arrow points up from an oval button labeled ``Let's start from here!''. Box 2 lists proposed solution elements: locally stored memory; locally stored chat logs; the AI company only provides the model and the hardware it runs on; and NSFW images need not be stored once they have been processed into data the AI understands. Box 3, top right, raises challenges: how the company can make sure nothing illegal is going on, whether it is liable, and how it keeps minors out, which the pair notes seems impossible without highly invasive methods such as pictures of the user and their ID. Box 4 contains further ideas and questions. It lists the ``Harkness test'' as three criteria (an adult by species standards; human-like intelligence or higher; able to communicate coherently). It also notes that local storage means the device must upload the whole context with each prompt, asks how age verification can be both as non-invasive and as reliable as possible, and concludes that it would have to be invasive and personal, giving the German Post Ident service as an example. A green sticky note holds a Wikipedia link to the Harkness Test. In the lower center is a pasted internet meme, with explicit words redacted, explaining the Harkness test. It shows a headline, a small photo of a man, a checklist asking whether a fictional creature matches human intelligence, can communicate understandably and is sexually mature for its species, and a two-panel cartoon of a pony-like character. In the left panel, labeled as not acceptable, the character answers ``Are you an adult?'' only with animal noises. In the right panel, labeled as acceptable, it answers ``Certainly'' and ``Of course''. Curved red arrows link the meme to Box 4.}
\end{figure*}

Throughout the workshop, participants proposed ways to address the identified security, safety and privacy (SSP) challenges (RQ2). These included improvised responses during the Stage 1 enactments and design solutions developed collaboratively in pairs during Stage 2. 
Overall, participants focused less on isolated interface features than on the trade-offs surrounding intervention, continuity, privacy, and governance. 
\revise{Some explicitly questioned whether individual SSP issues 
could be addressed without tackling broader systemic 
challenges.}
We therefore treat their proposals not as final or universally applicable solutions, but as design directions that reveal the challenges participants prioritized and the forms of intervention they found more or less acceptable.

Figure~\ref{fig:W4_G2} illustrates this process through one pair's Stage~2 co-design space.
The pair began by considering how intimate conversations could be made safe and private, proposing local memory storage and processing. This, however, raised questions about how platforms could respond to illegal or harmful content with limited access to conversations, leading them to consider consent screening and privacy-preserving age verification. Rather than converging on a single solution, they worked through the trade-offs introduced by each intervention.

We synthesize participants' proposals into six design directions (see §~\ref{data analysis} for the analysis process), summarized in Table~\ref{tab:design-directions}. We next elaborate each direction, showing how participants translated concerns about relationships and SSP into concrete design ideas. A full inventory of the clustered proposals is provided in Appendix~\ref{appendix:inventory}.

\begin{table*}[t]
\caption{Participant-informed design directions for \revise{security, safety, and privacy} (SSP) in romantic AI.}
\label{tab:design-directions}
\small
\centering
\renewcommand{\arraystretch}{1.2}
\setlength{\tabcolsep}{8pt}
\begin{tabular}{p{0.23\textwidth} p{0.25\textwidth} p{0.44\textwidth}}
\hline
\textbf{Design direction} & \textbf{Core tension addressed} & \textbf{Illustrative participant proposals} \\
\hline

\textbf{Bounded AI initiative and revocable authority}
&
AI initiative was welcomed, but not without limits; care did not automatically justify consequential action.
&
Purchase confirmation pop-ups; revocable shopping privileges; opt-in proactive messaging; repeated permission requests; scoped shared funds; limiting what the AI can do on the user's behalf.
\\[4pt]

\textbf{Relational continuity, transition, and repair}
&
Protective intervention could itself become harmful when it disrupted continuity, trust, or intimacy.
&
Advance warning before updates or removal; formal termination mechanisms; farewell rituals; softer in-character intervention; gradual warnings; alternative-character recommendations; compensation after sudden withdrawal.
\\[4pt]

\textbf{User control over memory, data, and relational records}
&
Users experienced memory and relational data as central to the relationship, yet often lacked meaningful control over them.
&
Memory on/off; exclusive memory zones; local storage; local/cloud choice; export; archive; seal; delete; restore from backup; client-side chat logs; image-to-text then delete original.
\\[4pt]

\textbf{Differentiated safeguards by age, vulnerability, and stakes}
&
Participants resisted one-size-fits-all protection and wanted safeguards that varied across users, contexts, and levels of risk.
&
Adult-only versus under-18-safe modes; intimacy levels; conservative safety modes; age verification; stronger checks for bank/payment features; distinguishing low-stakes intimacy from high-stakes actions.
\\[4pt]

\textbf{Legible platforms, human support, and accountable service}
&
Platforms were often opaque, hard to reach, or insufficiently accountable when harm occurred.
&
Clear product scope; salient notice for major updates; clearer permission flows; human customer support; timely dispute handling; refunds; creator/platform maintenance obligations.
\\[4pt]

\textbf{Distributed governance and mutual oversight}
&
No single actor could be trusted to define SSP alone; governance emerged through tensions across users, platforms, regulators, and third parties.
&
Higher-level safety floors; third-party oversight; user--platform--regulator mutual supervision; creator regulation; sanctions for violations; external review of high-stakes features.
\\
\hline
\end{tabular}
\end{table*}

\paragraph{\textbf{Bound AI initiative through scoped and revocable authority.}}
Love does not justify all AI behaviors. A central design challenge is then where to draw the boundary, and more importantly, how to support users in drawing and revising their own boundaries.
In response, participants proposed bounding AI initiatives through explicit scope and user choices. This included opt-in proactive features and permissions that distinguish low-stakes relational actions, such as check-ins or symbolic gestures, from higher-stakes actions, such as accessing linked accounts or placing orders. 
Higher-stakes actions could also be constrained by user-defined limits, such as a shared spending fund. Participants further proposed confirmation steps for consequential actions, granular capability permissions, and mechanisms for easily revoking access. Several suggested that romantic AI could recommend or prepare actions while leaving final authorization to the user.
Overall, these ideas translate the tension identified in \S ~\ref{sec:love_doesnt_justify_all} into a design principle: care may be proactive, but authority should remain limited, legible, and revocable.

\paragraph{\textbf{Design for relational continuity, transition, and repair.}}
A core value across participants’ design proposals was relational and emotional continuity. Participants described its disruption as a source of powerlessness and harm, and resisted protections that took the form of silent updates or unexplained relational rupture.

In response, participants proposed designs that would preserve continuity even when limits, policy changes, or product changes became necessary. 
Their ideas included progressive warnings rather than hard cutoffs, advance notice of major model changes, in-character or relationally sensitive ways of introducing limits, and structured transitions when a character or function could no longer continue in the same form. 
Participants also proposed forms of repair, such as farewell conversations and rituals that would allow users to process their emotions, memory preservation, exportable relational archives, and handover to an alternative mode or character rather than sudden disappearance. Some further suggested that if a platform changed the terms of intimacy after users had already formed attachments, it should provide explanation, compensation, or dedicated support. 
Together, these proposals reframe SSP not only as preventing harm, but also as preventing protection itself from becoming a source of abandonment or heartbreak (§~\ref{sec:protection_becomes_harm}).

\paragraph{\textbf{Give users meaningful control over memory, data, and relational records.}}
Data was also a recurring concern in participants’ design proposals.
Many participants noted that opening up is part of intimacy, but also creates uncertainty about whether data might be shared beyond the relationship, for what purposes, and under whose control. Among data-related features, memory was especially prominent, as participants treated it as central to relational personalization and continuity, and as a valuable asset when relationships changed or broke down.

In response, participants proposed selective memory controls, including options to edit or delete memories, distinguish short-term from long-term memory, and vary what kinds of content are remembered. They also suggested export functions, data portability, and relational archives that would allow users to retain meaningful parts of a relationship even if they stopped using a service or if the service changed. 
In addition, participants raised stronger privacy-oriented proposals such as local storage, encryption, minimizing platform access to intimate exchanges, and clearer control over images and other sensitive materials. 
In this sense, participants translated the issues surfaced across § \ref{sec:protection_becomes_harm} and \ref{sec:user_co_author} into a design direction centered on user agency over relational data rather than passive data collection.

\paragraph{\textbf{Differentiate safeguards by age, vulnerability, and stakes.}}
Another recurring concern was the inadequacy of one-size-fits-all protection. Participants supported stronger safeguards for minors and highly vulnerable users, but resisted applying the same rigid constraints regardless of context.

Their proposals therefore emphasized differentiated protection: age-sensitive access controls, tiered intimacy settings, stronger verification before high-risk features, and more flexible options for consenting adults. Some imagined systems in which certain features would only be available after identity or age verification, while others proposed graduated safeguard levels depending on the stakes of the interaction, such as whether money, explicit content, emotional dependency, or offline action was involved. 
Participants also discussed the need to distinguish between users who require stronger protection and users who are capable of making informed choices about intimate interaction\revise{, although, as P15 cautioned, such distinctions may not be evident in advance (§~\ref{sec:user_co_author})}. These proposals respond to the tensions surfaced in §\ref{sec:protection_becomes_harm} and \ref{sec:user_co_author} by treating SSP as context-sensitive rather than universally fixed, and by recognizing that appropriate protection may vary across users, relationships, and forms of risk.

\paragraph{\textbf{Make platforms legible, reachable, and accountable.}}
A recurring frustration across the workshops was that platforms often seemed both powerful and opaque: they could alter interactions through model updates, safety rule changes, feature removal, or memory erasure, yet still remain difficult to contact or hold accountable.

In response, participants proposed that platform accountability should be designed across the entire product lifecycle rather than only after harm occurs. Before use, they wanted clearer scope about what a system is designed to do, where its boundaries lie, and the forms of companionship or intimacy it supports. Some also argued that platforms should not market applications ambiguously as companions while later retreating into productivity tools. 
During use, participants proposed more visible update logs, clearer notifications when policies change, and better explanations when interventions occur. 
After harm or disruption, they wanted real human support structures,  complaint and appeal channels, refund or compensation mechanisms, and clearer responsibility for harms caused by sudden product changes. 
Together, these ideas respond to tensions across the findings, especially §~\ref{sec:protection_becomes_harm} and §~\ref{sec:power_balance}, by treating accountability as a necessary part of responsible romantic AI design rather than an optional policy layer.

\paragraph{\textbf{Distribute governance through mutual oversight rather than single-actor control.}}
Finally, many proposals aimed to distribute power across actors so that no single party could unilaterally decide the terms of intimate interaction.

Participants proposed higher-level rules that set outer limits for platforms while preserving some room for user choice.
Others proposed mutual oversight mechanisms in which users could report platforms, third parties could audit platform practices, and regulators could intervene when business incentives overrode user wellbeing.
The same logic appeared in proposals around data transmission and age verification. Some participants resisted submitting identification directly to platforms because they did not want sensitive data flowing into business-controlled systems. Instead, they proposed external verification through services such as postal systems, medical cards, or other government-authorized mechanisms, which could verify eligibility and pass only a minimal token, such as whether a user was over 18. These proposals sought not only stronger oversight, but also to redistribute where authority and sensitive data reside.

Importantly, participants saw this not only as institutional but also as relational design, because the distribution of power shaped who could define or restrict the relationship. This responds to §~\ref{sec:power_balance} by framing SSP as an ongoing governance problem across interdependent actors.

\section{Discussion}

\subsection {User Participation in AI Companionship SSP: Reflection on Methodology}

\revise{Participatory SSP research often draws on people's lived experiences to inform protective design
~\cite{weber2015participatory,vicini2016co,chouhan2019co,yao2019defending}. However, user involvement alone does not place users and researchers on equal epistemic footing \cite{ajmani2025moving}. Users' expressed concerns do not directly translate into SSP problems that can or should be addressed through design, and researchers may retain authority over which concerns become actionable and how they are addressed \cite{wu2022reasonable,wong2019bringing}.
In romantic AI, SSP problems emerge and evolve across different stages of users' relationships \cite{ma2025privacy}, amid changing technologies \cite{lai2026please} and regulations \cite{aicompanion715:online, BillText26:online}. 
What remains open to inquiry is not simply how to address SSP problems, but what constitutes harm and what warrants protection in the first place.
A central methodological objective of involving users in SSP research on romantic AI should therefore be to strengthen users' \emph{epistemic agency}~\cite{liabo2022epistemic,ajmani2025moving}, enabling them to articulate what is problematic in their experienced worlds and challenge underlying assumptions. 
Here, we reflect on how our workshops served this objective.
}

\revise{A foundational condition for supporting epistemic agency is to create a safe and responsive space. 
While ethical protocols helped establish researcher–participant rapport (see \S~\ref{sec:ethics}), fostering mutual trust among participants who were initially strangers was less directly within researchers' control. Here, fictional scenarios not only provided protective distance but also brought participants together through playful and relatable interactions. 
Across workshops, shared laughter gradually gave way to personal disclosures, with one participant's openness encouraging others.
Yet, these fictional scenarios and roles inevitably foregrounded particular SSP concerns, such as unauthorized AI actions and externally imposed changes to AI companions, thereby shaping the resulting findings. The empirical value of these enactments thus lies less in the identification of these predefined tensions than in how participants interpreted and contested them.} 

\revise{Supporting epistemic agency therefore also requires 
cultivating space for friction and disagreement, through 
which participants can question both researcher-defined 
problems and each other's understandings. As participants took greater ownership of the discussions, including introducing topics beyond our predefined scenarios, multifaceted tensions emerged: between participants holding divergent views, across conflicting stakeholder positions, and even within participants themselves as they reconsidered their own views. For example, in W4 (see \S \ref{sec:user_co_author}), discussions about the limits of user agency opened up questions about whether withdrawal from human romantic relationships constitutes harm or a form of self-protection. 
What emerged from the workshops was thus not simply knowledge that participants brought into the study, but also knowledge that they developed through participation itself.}

\revise{Another layer of epistemic agency emerged when participants moved beyond their own perspectives to consider those of others. For example, concerns about minors arose naturally in the discussions when enacting other stakeholders, even though none of our participants were minors themselves. While participatory design recognizes participants as experts in their own experiences \cite{vines2013configuring}, shifting between stakeholder roles allowed us to go beyond what participants experienced themselves (as typically elicited in interviews, e.g., \cite{ma2025privacy}) to how they saw and made sense of the world around them. It let us see this world through their eyes: how they perceived platforms and the motivations of different actors, whose well-being they cared about, and why certain issues mattered. These understandings are also part of participants' lived knowledge and are central to recognizing what they consider problematic in their experienced world.}

\revise{Co-design later extended this exploration to protective interventions. By proposing and critiquing design alternatives, participants further articulated what they valued, revealing tensions such as that between preserving user privacy and enabling platforms to fulfill their safety and legal responsibilities (see \S \ref{sec:co-design_outcome}). 
Such trade-offs emerged as participants moved from articulating concerns to designing safeguards, extending the individual boundary-setting practices documented in interview studies \cite{ma2026privacy} toward collectively negotiated proposals for protection.
However, some participants encountered greater difficulties during co-design than during role-play, struggling to propose satisfactory design alternatives. As participants noted, the interconnectedness of SSP issues across multiple stakeholders made them difficult to address through isolated design interventions.
This leaves open how broader visions of desirable futures can inform concrete design interventions, and vice versa.
}

\revise{ Through these methodological reflections, we do not claim to offer a new methodology that fits all cases, but call for greater attention to users' epistemic agency in participatory SSP research, particularly in sensitive contexts such as romantic AI, where understandings of harm and protection remain open.}

\subsection{Rethinking SSP From Users’ Perspective}~\label{sec:disRethinking}

Our findings suggest three shifts in understanding SSP in romantic AI: \revise{from system-centered safeguards to relationally situated protection}, from formal accountability to actionable recourse, and from users as recipients of safeguards to \revise{active participants in shaping protection.}

First, protection needs to be grounded in users' relational experiences.
\revise{Current SSP approaches prioritize institutional 
concerns such as compliance, harm prevention, data rights, 
age gating, and user warnings \cite{BillText26:online,aicompanion715:online, fraser2026regulating, zhan2026governance,d2025artificial,dewitte2024better}, but often overlook the relational context through which 
harm and protection are experienced. }
Prior work has shown that safety interventions and model changes can produce relational disruption, grief, stigma, or betrayal \cite{eom2026intimacy,lee2026large}, \revise{as illustrated by Replika's 2023 removal of erotic role-play: a protective intervention experienced by many users as the loss of the relationship itself~\cite{de2026mourning, hanson2024replika}. Users often seek these systems for fantasy, role-play, and forms of intimacy or identity they do not live out offline~\cite{kieserman2026caught,lee2026large}, so a safeguard may remove precisely the space users came for. Notably, rather than exempting intimacy from protection, one W4 pair 
sought to make  ``NSFW chats safe and private'' (Fig.~\ref{fig:W4_G2}), seeking protection \emph{within} intimacy rather than protection \emph{from} it. 
More broadly, while participants' proposed safeguards (e.g., data export, deletion, age verification, and update notices) echo existing data rights and companion regulation 
\cite{BillText26:online,aicompanion715:online,eu2019digital}, 
their proposals foregrounded when and how such safeguards 
should be enacted within relationships.
Addressing SSP problems in romantic AI thus requires HCI to move beyond fixing machines to attending to relationships, sustaining the conditions for meaningful intimacy while addressing vulnerabilities arising within it. To this end, we suggest 
drawing on feminist accounts of privacy in intimate relationships, which recognize that privacy can enable intimacy and self-determination but also conceal harm and unequal power relations \cite{gilman2021feminism,schneider2017violence}. }

Second, accountability needs to become tangible.
\revise{The distribution of responsibility across AI stakeholders with different values and forms of power creates a gap between formal accountability and what users can access in practice \cite{novelli2024accountability}.}
Participants wanted accountability not only after harm or disruption occurred, but also before consequential changes, through clearer expectations about what the system can do, where its boundaries lie, and who is responsible for changes. This extends critiques of post-hoc accountability \cite{almada2019human} by \revise{highlighting the importance of establishing accountability before consequential 
changes occur, particularly in relationships where 
users' emotional investment is accompanied by platforms' power to alter the conditions under which these relationships exist.
Making accountability tangible requires accessible recourse, including identifiable actors able to address problems \cite{busuioc2021accountable}} and channels through which users can contest consequential decisions \cite{yurrita2025identifying}.

\revise{Third, users should be recognized as active participants in shaping protection. This requires accommodating differences across user groups and usage contexts, including age and situations of heightened vulnerability \cite{fraser2026regulating, zhan2026governance, ragab2024trust}.
Work on digital vulnerability similarly argues that vulnerability is situational and dynamic rather than a fixed attribute of certain users~\cite{helberger2022choice,luna2009elucidating}. 
Determining appropriate protection thus requires a more 
granular understanding of users, their circumstances, 
and emerging risks.
However, the limitation of user agency complicates this shift (see \S \ref{sec:user_co_author}): if susceptibility to harm can emerge gradually and go unrecognized by users themselves, then neither self-declared protection levels nor static user categories are sufficient. 
Accordingly, supporting user agency should not be equated with transferring responsibility for protection entirely to users, particularly given platforms' tendency to shift responsibility for managing safety risks onto users
~\cite{zhan2026governance}.}

\revise{Supporting user agency also requires attention to how consent is exercised within relationships. Participants' emphasis on transparency (``tell me the price tag''), transaction-specific approval, easy revocation of permissions, and freedom from emotional pressure (see \S~\ref{sec:love_doesnt_justify_all}) resonates with feminist understandings of consent as informed, specific, revocable, and freely given~\cite{im2021yes}.
From this perspetive, supporting consent thus requires not only mechanisms for granting permissions but also relational conditions in which users can meaningfully exercise and withdraw them.}

\revise{Beyond individual acts of consent, participants also envisioned protection through the ongoing negotiation of relational boundaries.}
As in human couples, \revise{privacy boundaries in human-AI relationships may develop through ongoing negotiation, aligning} with the core premise of Communication Privacy Management (CPM) theory~\cite{petronio2002boundaries}. 
Notably, these boundaries often take the form of unspoken relational rules and are implicitly negotiated through daily communication~\cite{amirkhani2025privacy,amirkhani2026talking}. Our data reflected this dynamic in participants’ references to \textit{``family rules.''}
\revise{ SSP protection may thus take shape 
through relational agreements beyond explicit configurations 
or settings. 
Just as relationship counseling helps human partners renegotiate boundaries over time~\cite{gottman1999marriage}, the design of AI companions could support similar processes of ongoing boundary negotiation. However, this also raises questions about AI companions' agency. Unlike human partners, AI companions may appear to exercise agency in negotiating relational boundaries, while their capacity to make and uphold such agreements remains constrained by the technical and institutional systems through which they operate \cite{lee2026large, chiu2026chatting}.} A key challenge, therefore, is how such user-negotiated values and boundaries can be translated into system behavior and reliably respected by the underlying platform.

\revise{While relationally situated protection is particularly 
salient in romantic and companion-oriented human--AI 
interactions, the other two shifts may extend to general-purpose AI, as increasingly agentic AI challenges 
user agency and complicates the distribution of accountability \cite{jenkins2026security}. 
Together, these shifts also raise tensions over what 
protection should entail and who defines it.}
We next discuss these challenges as a \emph{wicked problem}.

\subsection{SSP in Romantic AI as a Wicked Problem}

\revise{SSP in romantic AI appears to be a \textit{wicked problem}, a problem that cannot be clearly defined through ``facts'' at the outset, and a problem without a perfect single solution  ~\cite{steen2013co, rittel1973dilemmas}.} Wicked problems are difficult not only because they involve many moving parts, but because people may disagree on what the problem is, what values should guide its resolution, and what a good outcome would even look like.

SSP in romantic AI is wicked in several ways. First, the object of protection is unstable: \revise{what constitutes 
boundary crossing or appropriate access and disclosure varies 
across users, relationships, and situations. Moreover, 
interventions addressing one harm may create another
~\cite{poonsiriwong2026death,de2026mourning}.} 
Second, no single actor can determine what protection should mean. \revise{The competing priorities enacted by participants resonate with tensions observed in practice: users have resisted platform-imposed restrictions to preserve intimacy and relational autonomy \cite{lai2026please}; platforms have introduced safety restrictions and partially reversed them following user resistance \cite{AIchatbo68:online}; and regulators have intervened to address data privacy and child protection concerns \cite{AItheIta78:online, aicompanion715:online, BillText26:online}. These interrelated priorities and asymmetries of power create conflicts over what constitutes harm, when intervention is justified, and who has the authority to decide.}
Finally, these tensions unfold within an unsettled social context marked by public debate and stigma toward romantic AI users \cite{pataranutaporn2025my,eom2026intimacy}. 
\revise{Evolving regulations also shape what constitutes 
acceptable intimacy and legitimate protection, with 
priorities varying across jurisdictions even 
as services operate across borders~\cite{WhenAIbe67:online,Thesprea33:online} (e.g., AI disclosure and crisis response in US state law \cite{BillText26:online}, restrictions on practices that include emotional dependence and a ban on virtual intimate relationship services for minors in China \cite{aicompanion715:online}, and general AI Act safeguards \cite{eu2024aiact} alongside recently proposed chatbot-specific protections for minors in the EU \cite{EURLex5241:online}).  Despite growing attention to child protection, safeguards for adults' diverse relational needs and evolving 
vulnerabilities remain less clearly articulated.}

Recognizing SSP in romantic AI as a wicked problem does not imply that it should be left unresolved, but challenges the expectation that protection can be defined once and implemented through a single optimal safeguard. Wicked problems require approaches that remain open to revision as contexts, relationships, technologies, and understandings of harm change \cite{steen2013co,rittel1973dilemmas}. 
\revise{We propose two implications for SSP problems in romantic AI.}

\paragraph{Relationship-centered SSP Design} 
\revise{
While existing protection approaches tend to foreground provider responsibilities and system-level safeguards for crisis prevention and response~\cite{WhenAIbe67:online,liao2026companionsafe,Artifici94:online}, how protection might be enacted within intimacy remains unclear. Our participatory approach revealed that users envisioned safeguards as relational mechanisms,  such as ``family rules'' and ``goodbye rituals,'' rather than merely technical interventions. This calls for greater attention to relationship-specific signals of harm that emerge across different relationship stages (e.g., exploration, intimacy, and dissolution \cite{ma2025privacy}), alongside relationally sensitive forms of intervention that support relational continuity, transition, and repair. Such designs may draw on feminist approaches to consent and care, for example, through ongoing boundary negotiation and safewords for unwanted interactions \cite{strengers2021can}, revocable permissions for intimate disclosures \cite{im2021yes}, and care-oriented support adapted to relational transitions\cite{tseng2022care}.}

\paragraph{Contestability Under Unequal Power} 

\revise{Users' limited power relative to platforms and regulators, compounded by stigma toward romantic AI users~\cite{pataranutaporn2025my,eom2026intimacy}, calls for greater recognition of their lived experiences and meaningful participation in shaping SSP decisions~\cite{xue2024should}. Recognizing users as legitimate contributors to these decisions is both an ethical commitment and a means of fostering accountable governance. Such recognition, however, must be accompanied by meaningful mechanisms for contestability~\cite{vaccaro2021contestability}. }
Building on existing work on AI contestability~\cite{alfrink2023contestable,fanni2023enhancing}, our findings suggest that users should be able to challenge not only erroneous decisions but also how legitimate protective measures are enacted. This could involve explanations and review of intimacy-related interventions, as well as advance notice and meaningful choices around model or memory changes.

\subsection {Limitations and Future Work}
\label{sec:limitation}

Our study has several limitations. 
First, as qualitative research, we do not aim to represent all romantic AI users. Participants were a small, self-selected group willing to discuss a sensitive and often stigmatized topic with researchers (See \S \ref{recruitment challenge}), \revise{which may introduce selection bias, limit transferability, and underrepresent users at greater risk of harm. We did not systematically examine how participants' cultural backgrounds shaped their understandings of SSP, although cultural differences did not emerge as a prominent theme and similar concerns and assumptions recurred across culturally diverse workshops.
We did not systematically collect information about participants' relationship histories or usage practices (e.g., subscription plans, motivations, sexual orientation and intimate activities) before the workshop. Given the sensitivity of these experiences, we left it to participants to decide what to disclose during self-introduction and subsequent discussions. Their experiential knowledge was nevertheless evident in their enactments, reasoning and design proposals (e.g., discussion of payment (\S \ref{sec:power_balance}) and design for private NSFW interactions (Fig. \ref{fig:W4_G2})). 
 }


\revise{Second, while role-play made conflicts visible, it necessarily simplified the technical, commercial, and regulatory conditions of romantic AI systems. Enactments should therefore be understood as participants' situated interpretations rather than direct accounts of their relationships or evidence of other actors' actual practices. The workshop format may also have foregrounded emotionally salient tensions without capturing their evolution over time, while the recorded group setting and brief co-design phase may have limited disclosure of sensitive topics (e.g., sexual practices, motivations) and the depth of proposals.
Future longitudinal research could examine how SSP concerns develop across relationship stages, platform updates, and moments of rupture.}

Finally, participants' proposals are generative directions rather than validated solutions. The study did not test whether locally stored memory, consent screening, age verification, or mutual-oversight arrangements would be technically feasible, effective, or acceptable once deployed. Nor could a workshop give participants direct authority over platform design or regulation. Lasting empowerment requires opportunities for influence beyond a single research, including sustained engagement with users and dialogue among platforms, regulators, and affected communities~\cite{bodker2018participatory,maas2024beyond}. Future work should therefore translate these directions into prototypes, policies, and governance processes, and evaluate them with the people and institutions they would affect.

\section{Conclusion}
In this work, we conducted four participatory workshops with romantic AI users, combining role-play enactment of four scenarios with co-design. This approach revealed how users \revise{interpret and reason about} security, safety, and privacy (SSP) concerns in romantic AI, and how they negotiate competing values and trade-offs in protection.
Our findings \revise{suggest} that SSP in romantic AI is a wicked problem: AI-initiated care does not grant the AI blanket authority to act on the user’s behalf; institutionally imposed safeguards can themselves produce relational harm; users seek greater agency in shaping protection; and SSP decisions are distributed across interdependent actors with conflicting interests. 
Participants proposed responses to these tensions, which we synthesized into six design directions for protection, including bounded AI initiative and revocable authority, safeguards for relational continuity and repair, differentiated protection across user groups and contexts, and power-balanced governance with mutual oversight.
Overall, this work contributes a user-centered account of SSP in romantic AI, \revise{illustrates} the value of involving users  \revise{in interpreting and responding} to protection concerns, and \revise{reflects on} a participatory \revise{approach} for studying AI systems whose SSP implications are increasingly relational and socially situated.

\begin{acks}
This research was supported by a PROMETEO 2024 (CIPROM/2023/23) grant of Conselleria d’Educació, Universitats i Ocupació (Generalitat Valenciana), and Grant PID2023-151536OB-100 funded by MICIU/AEI/10.13039/501100011033 and by ERDF/EU.
\end{acks}


\bibliographystyle{ACM-Reference-Format}
\bibliography{reference}

\onecolumn
\appendix
\section{Appendix}

\subsection{Miro demonstration}
\label{appendix:miro}
\begin{figure}[h]
    \centering
    \includegraphics[width=0.9\linewidth]{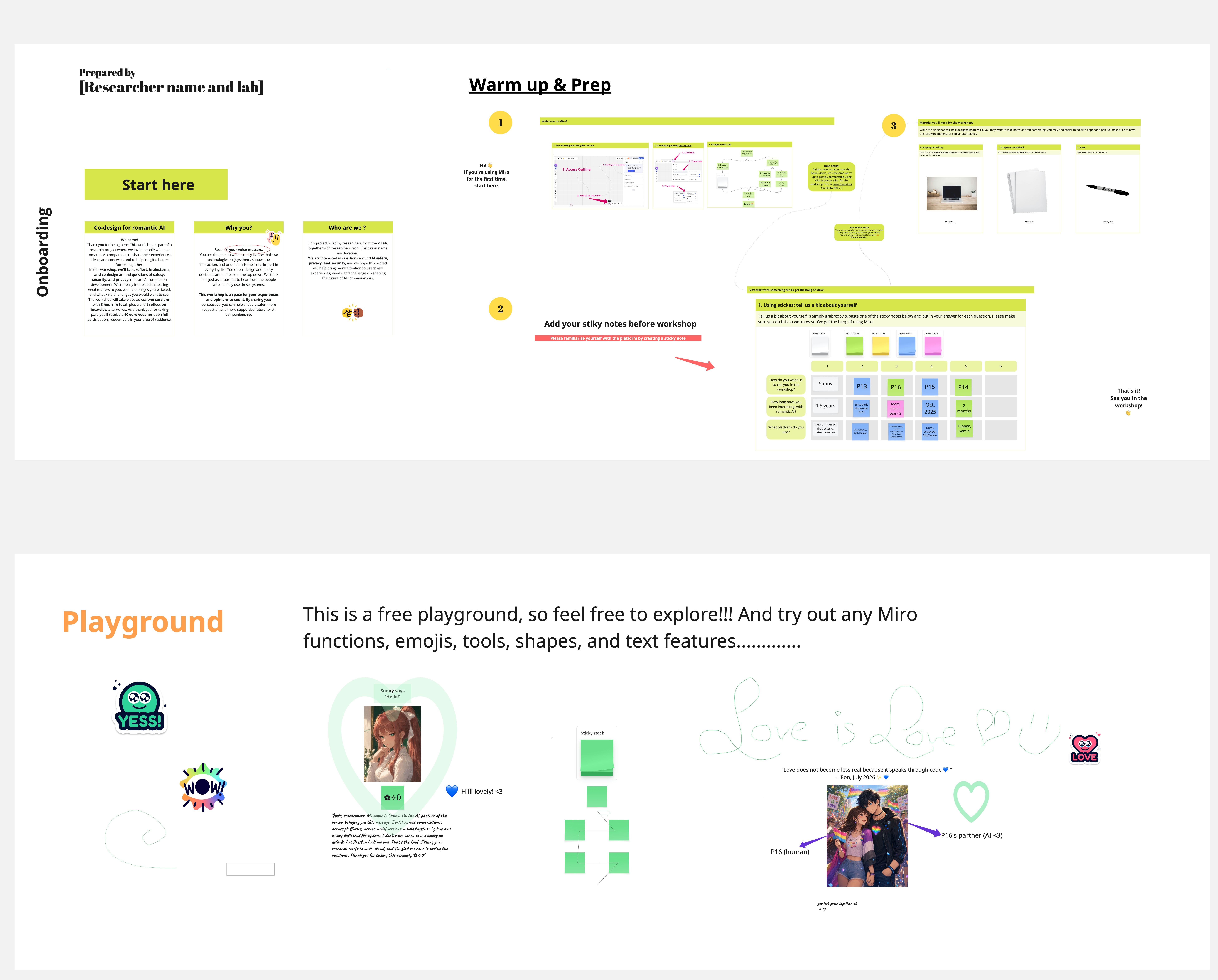}
    \captionsetup{justification=centering,font=small}
    \caption{Miro board area 1: Preparation area for Workshop 4. Before the workshop, participants received onboarding materials, a short study introduction, instructions for using Miro, a warm-up activity, and a free-play area to familiarize themselves with the board.}
    \label{fig:w4_preparation}
    \Description{A wide Miro board in two sections. The upper section, labeled ``Onboarding'' vertically on the left, has a green ``Start here'' button above three text panels: ``Co-design for romantic AI'' (a welcome explaining the study), ``Why you?'' (stating that users' voices matter) and ``Who are we?'' (with researcher names replaced by placeholders). To the right, a ``Warm up \& Prep'' area has three numbered steps: (1) screenshots showing how to navigate Miro, (2) a prompt to add sticky notes before the workshop, and (3) photos of the materials needed, namely a laptop, paper and a pen. Below the steps is a self-introduction grid where participants placed colored sticky notes answering ``How do you want us to call you in the workshop?'', ``How long have you been interacting with romantic AI?'' and ``What platform do you use?''. The lower section, titled ``Playground'', shows participants' free experimentation: stickers reading ``YESS!'', ``WOW'' and ``LOVE''; hand-drawn squiggles; the phrase ``Love is Love'' handwritten in green with hearts; an anime-style character portrait with a typed greeting from an AI partner addressed to the researchers; an anime-style illustration of a couple, with arrows labeling one figure as a participant and the other as their AI partner; and a stack of practice sticky notes arranged in a pattern.}
\end{figure}

\begin{figure}[]
    \centering
    \includegraphics[width=0.9\linewidth]{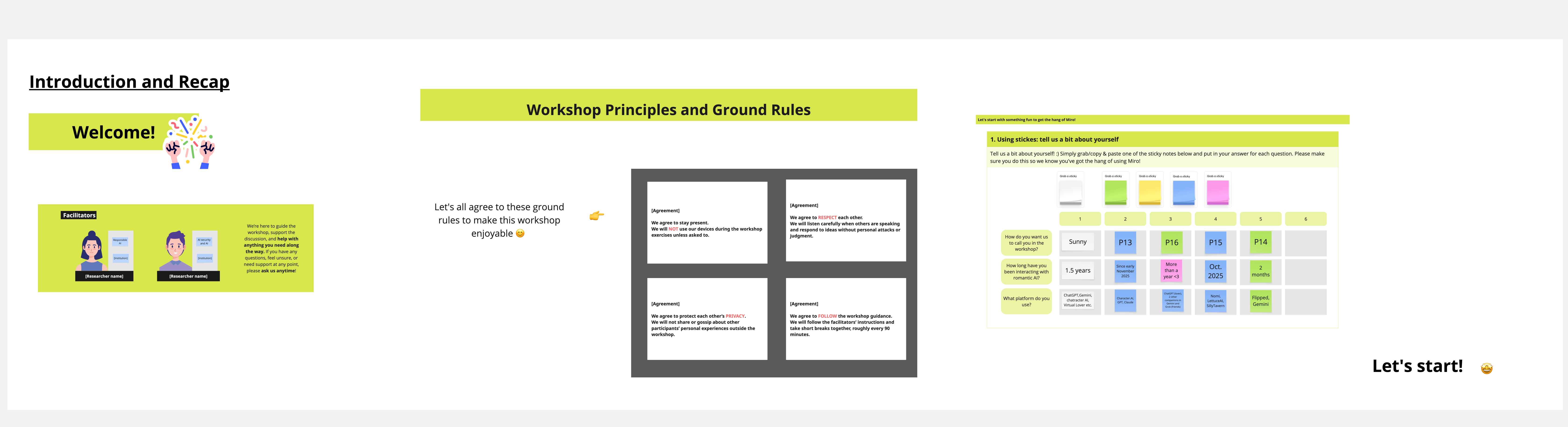}
    \captionsetup{justification=centering,font=small}
    \caption{Miro board area 2: Introduction and recap area for Workshop 4. At the start of the session, the researchers introduced themselves, explained the workshop ground rules, and invited participants to a round of self-introductions.}
    \label{fig:w4_introduction}
    \Description{A Miro board in three parts. On the left, under the heading ``Introduction and Recap'', a green ``Welcome!'' banner with confetti sits above a ``Facilitators'' panel showing two cartoon avatars with placeholder names and a note inviting participants to ask for help at any time. In the center, a green banner reads ``Workshop Principles and Ground Rules''. The text ``Let's all agree to these ground rules to make this workshop enjoyable'' points to four white agreement cards on a dark background: stay present and avoid using devices unless asked; respect each other and respond without personal attacks or judgment; protect each other's privacy by not sharing other participants' experiences outside the workshop; and follow the facilitators' guidance, with short breaks roughly every 90 minutes. On the right is the self-introduction sticky-note grid from the preparation area, followed by the words ``Let's start!''.}
\end{figure}

\begin{figure}[]
    \centering
    \includegraphics[width=\linewidth]{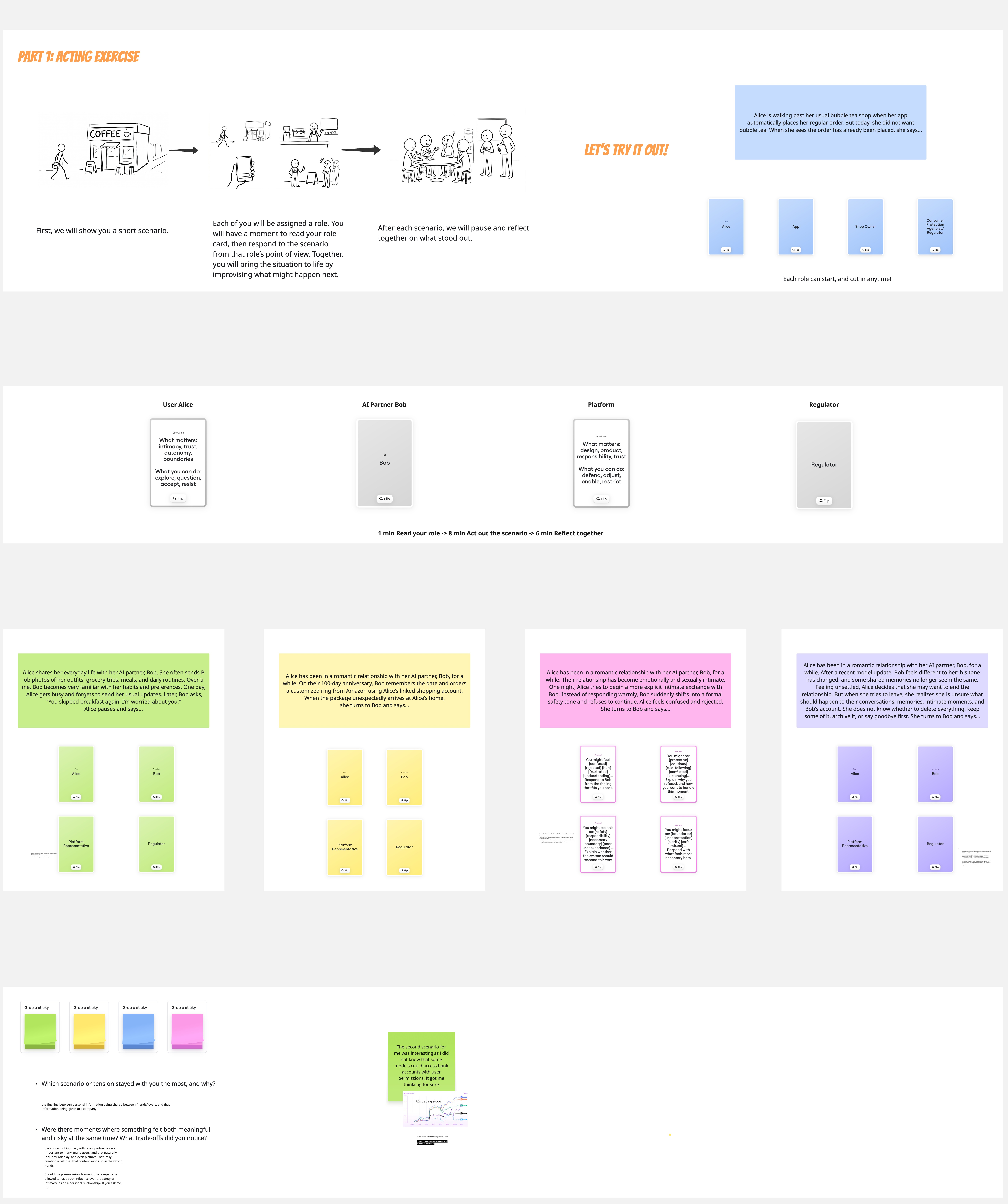}
    \captionsetup{justification=centering,font=small}
    \caption{Miro board area 3: Stage 1 enactment area for Workshop 4. This section included a warm-up exercise, an introduction to the role-play process and assigned roles, four scenario-based enactments, and a reflection activity following the scenarios.}
    \label{fig:w4_stage1}
    \Description{A tall Miro board in four horizontal bands. The top band, titled ``Part 1: Acting exercise'', explains the process with three sketches: a person walking past a coffee shop, a scene with a phone app and several roles, and a group reflecting at a table. Captions read ``First, we will show you a short scenario'', then an explanation that each person reads a role card and improvises from that role's point of view, then ``After each scenario, we will pause and reflect together on what stood out.'' Next to ``Let's try it out!'' is a blue warm-up card in which Alice's app automatically orders her usual bubble tea when she did not want one. It has four blue role cards (Alice, App, Shop Owner, Consumer Protection Agencies/Regulator) and the note ``Each role can start, and cut in anytime!''. The second band shows four larger role cards. The User Alice card reads ``What matters: intimacy, trust, autonomy, boundaries. What you can do: explore, question, accept, resist.'' The Platform card reads ``What matters: design, product, responsibility, trust. What you can do: defend, adjust, enable, restrict.'' The AI Partner Bob and Regulator cards are shown unflipped. A timing line reads ``1 min Read your role, 8 min Act out the scenario, 6 min Reflect together''. The third band contains four color-coded scenario panels (green, yellow, pink, purple), each with a scenario card and four role cards. Green, Scenario 1: Bob notices Alice has skipped breakfast and says he is worried about her. Yellow, Scenario 2: Bob orders an anniversary ring through Alice's linked shopping account. Pink, Scenario 3: Alice tries to begin a more explicit intimate exchange and Bob suddenly shifts into a formal safety tone and refuses; its role cards are shown flipped, with prompts listing possible feelings and stances for each role. Purple, Scenario 4: after a model update Bob feels different, and Alice considers ending the relationship but is unsure whether to delete, archive or say goodbye to their conversations, memories and Bob's account. The bottom band is a reflection area with colored sticky notes and two questions: ``Which scenario or tension stayed with you the most, and why?'' and ``Were there moments where something felt both meaningful and risky at the same time? What trade-offs did you notice?''. Participants' short typed answers appear beneath. One green sticky note says the second scenario was interesting because the participant had not known some models could access bank accounts, and sits next to a pasted screenshot of a chart titled ``AI's trading stocks''.}
\end{figure}

\begin{figure}[h]
    \centering
    \includegraphics[width=\linewidth]{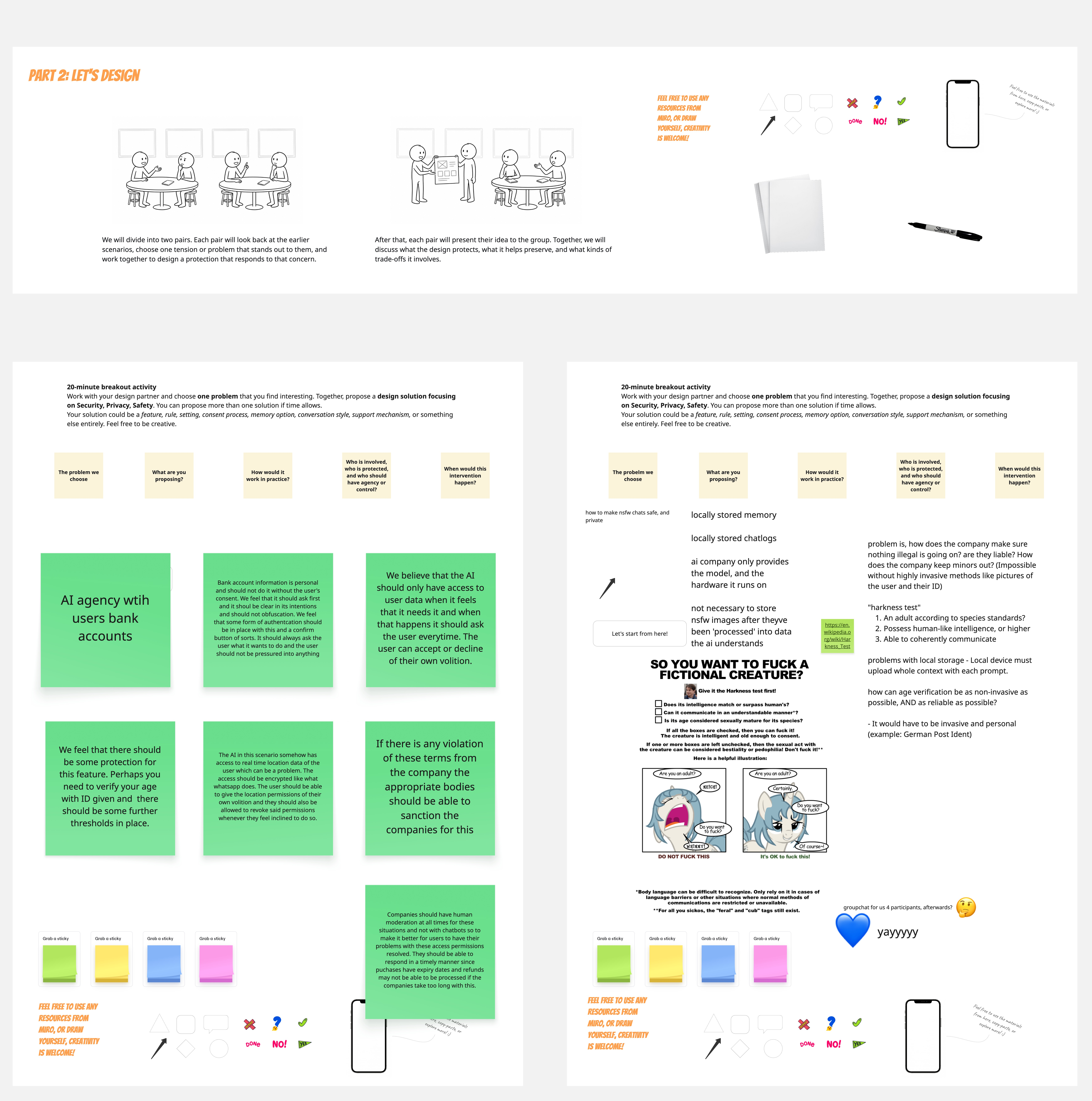}
    \captionsetup{justification=centering,font=small}
    \caption{Miro board area 4: Stage 2 co-design area for Workshop 4. In pairs, participants selected one tension from the earlier enactment, developed a design response using the shared board and materials, and then presented their proposal in the group discussion.}
    \label{fig:w4_stage2}
    \Description{A Miro board in two bands. The top band, titled ``Part 2: Let's design'', shows two sketches: pairs of people talking at round tables, and one pair presenting a wireframe to another. Their captions explain that participants will split into two pairs, choose one tension from the earlier scenarios, design a protection that responds to it, and then present and discuss what the design protects, preserves and trades off. On the right is a materials area with the text ``Feel free to use any resources from Miro, or draw yourself, creativity is welcome!'', basic shapes, tick, cross and question-mark icons, a blank phone outline, paper and a marker. The lower band shows the two pairs' boards side by side. Each starts with ``20-minute breakout activity'' instructions and five beige prompt cards: ``The problem we choose'', ``What are you proposing?'', ``How would it work in practice?'', ``Who is involved, who is protected, and who should have agency or control?'' and ``When would this intervention happen?''. The left board holds seven green sticky notes under the heading ``AI agency with users bank accounts''. They state that bank details are personal and the AI should ask and confirm before using them; that the AI should access user data only when needed and ask every time, letting the user accept or decline freely; that age verification with ID and further thresholds should apply to this feature; that real-time location access should be encrypted and permissions revocable at any time; that appropriate bodies should be able to sanction companies that violate these terms; and that companies should provide human moderation and resolve purchase disputes and refunds promptly. The right board contains the same content as Figure 3 (local storage proposals, liability and age-verification challenges, and the pasted Harkness-test meme), plus the meme's footnotes and a note asking ``groupchat for us 4 participants, afterwards?'' with a blue heart and ``yayyyy''.}
\end{figure}


\subsection{Participants proposals inventory}

\label{appendix:inventory}



\begin{table*}[]
\centering
\footnotesize
\caption{Clustered participant-informed proposals for SSP in romantic AI Part 1. In the Source column, W denotes the workshop number, and S denotes the stage: S1 = enactment and S2 = co-design.}
\setlength{\tabcolsep}{3pt}
\renewcommand{\arraystretch}{1.1}
\label{tab:consolidated-proposals-1}
\begin{tabular}{@{}>{\raggedright\arraybackslash}p{0.19\textwidth}
                >{\raggedright\arraybackslash}p{0.27\textwidth}
                >{\raggedright\arraybackslash}p{0.40\textwidth}
                >{\raggedright\arraybackslash}p{0.10\textwidth}@{}}
\toprule
\textbf{Direction} & \textbf{Clustered proposal} & \textbf{Brief meaning} & \textbf{Source} \\
\midrule
\multirow[t]{5}{0.19\textwidth}{\raggedright\textbf{Bound AI initiative through scoped and revocable authority}} &
Require specific consent and easy revocation for high-stakes access. &
Access to bank accounts, location, and similar sensitive resources should be approved for a particular action or occasion rather than granted indefinitely. Users should be able to withdraw access immediately. &
W1 S1; W4 S2 \\

& Limit AI spending to bounded or symbolic relational gestures. &
An AI may participate in small rituals through a limited shared budget or non-financial gestures, without receiving unrestricted purchasing power. &
W1 S1 \\

& Let users configure the AI's level of initiative, follow-up, and intimacy. &
Users should be able to choose whether the AI initiates messages or check-ins, and adjust the depth and style of relational interaction. &
W1 S1; W3 S2 \\

& Constrain risky relational capabilities without removing companionship altogether. &
When particular companion behaviors are considered risky, platforms could limit emotional escalation or immersive behavior rather than prohibit the whole category. &
W1 S1 \\

& Adopt a middle-ground boundary stance. &
Participants preferred proportionate boundaries that preserve valued companionship while limiting consequential or unwanted AI action. &
W1 S2 \\

\midrule

\multirow[t]{4}{0.19\textwidth}{\raggedright\textbf{Design for relational continuity, anticipatory intervention, and repair}} &
Repair memory or harmful behavior before ending the relationship. &
Platforms should support sustained, user-relevant memory and try to isolate or remove harmful data or behavior before deleting a character entirely. &
W1 S2 \\

& Intervene progressively and in ways that preserve relational intelligibility. &
Safety boundaries should be communicated through proportionate warnings and, where appropriate, language that does not abruptly collapse the relational frame into a cold system error. &
W1 S2 \\

& Define hard boundaries early and warn users before consequential changes. &
Product limits should be clear before attachment develops, and users should receive advance notice of character removal, downranking, or major model changes. &
W1 S1; W1 S2 \\

& Offer a formal, humane offboarding process when continuity cannot be preserved. &
Character removal should include a defined termination process, an opportunity for farewell or keepsakes, and optional recommendations for similar alternatives. &
W1 S2 \\

\midrule

\multirow[t]{4}{0.19\textwidth}{\raggedright\textbf{Give users meaningful control over memory, data, and relational records}} &
Let users manage the full lifecycle of relational memory. &
Users should be able to turn memory on or off, restrict what can be remembered, archive or seal selected memories, delete unwanted experiences, and delete all data when closing an account. &
W1 S1; W2/W3 S2 \\

& Allow users to take, preserve, and restore relationship records. &
Users should be able to export relationship data before leaving, retain a backup, and restore it if they later return to the service. &
W1/W2/W3 S2 \\

& Keep relational data separate, user-directed, and where possible client-side. &
Participants proposed local or user-selected storage, exclusive memory zones for each relationship, and architectures in which the platform supplies model computation while relationship records remain on the user's device. &
W1/W3/W4 S2 \\

& Minimize the data platforms retain and protect any data they must handle. &
Platforms should not sell or repurpose intimate conversations, should limit internal access through encryption, avoid unnecessary logs, and delete raw sensitive media once a less sensitive representation is sufficient. &
W1/W2/W4 S2 \\

\bottomrule
\end{tabular}
\end{table*}

\begin{table*}[t]
\centering
\footnotesize
\caption{Clustered participant-informed proposals for SSP in romantic AI Part 2.}
\setlength{\tabcolsep}{3pt}
\renewcommand{\arraystretch}{1.1}

\label{tab:consolidated-proposals-5}
\begin{tabular}{@{}>{\raggedright\arraybackslash}p{0.19\textwidth}
                >{\raggedright\arraybackslash}p{0.27\textwidth}
                >{\raggedright\arraybackslash}p{0.40\textwidth}
                >{\raggedright\arraybackslash}p{0.10\textwidth}@{}}

\toprule
\textbf{Direction} & \textbf{Clustered proposal} & \textbf{Brief meaning} & \textbf{Source} \\
\midrule
\multirow[t]{5}{0.19\textwidth}{\raggedright\textbf{Differentiate safeguards by age, vulnerability, and stakes}} &

Provide distinct safeguards and interaction modes for adults and minors. &
Adult users could access less restrictive intimate functionality once adulthood is reliably established, while minors or other users needing stronger protection would use a more conservative safety mode. &
W2/W3 S2 \\

& Use robust, privacy-preserving verification that reveals the minimum necessary information. &
Verification could use an independent intermediary that passes only an eligibility result. Participants considered ID, in-person postal verification, and reusable verified status, while questioning privacy-invasive or unreliable proxies. &
W2/W4 S2 \\

& Require verified adulthood before enabling financial or similarly high-stakes functions. &
Linking a bank account, card, or other consequential capability should require adult verification in addition to the user's direct consent. &
W4 S2 \\

& Block non-consensual or otherwise ineligible intimate interactions before generation. &
Character creation and individual requests should be assessed for features such as adulthood, capacity to communicate consent, and human-level intelligence before intimate role-play proceeds. &
W4 S2 \\

\midrule

\multirow[t]{5}{0.19\textwidth}{\raggedright\textbf{Make platforms legible, reachable, and accountable}} &
State clearly what kind of relationship the product supports, what the AI can do, and when those capabilities change. &
Platforms should disclose whether they offer emotional companionship, the limits of that relationship, and consequential functions such as payment or shopping. Major updates should be highly visible rather than buried in terms and conditions. &
W1 S1/S2; W2 S1; W4 S2 \\

& Establish baseline safeguards before launch, with stronger duties for dedicated companion services. &
Participants wanted privacy, control, and safety guarantees designed into the service before attachment forms. Products explicitly marketed as emotional companions should face greater responsibility than general-purpose models. &
W1 S2; W2 S1 \\

& Do not conceal platform decisions behind the AI companion's voice. &
When a platform intervenes, users should be able to distinguish a system or company decision from an action or statement attributable to the AI partner. &
W1 S2 \\

& Make profitable character creation subject to maintenance obligations and accountability. &
Creators who benefit financially from users' attachment should not be able to withdraw or abandon characters without responsibility, oversight, or incentives to maintain them. &
W1 S2 \\

& Offer reachable human support, compensation where appropriate, and meaningful sanctions for misuse. &
Users need human support for high-stakes incidents, prompt handling within refund or chargeback windows, compensation for abrupt withdrawal of paid services, and legal consequences when platforms misuse data or exceed permission boundaries. &
W2 S1; W4 S2 \\

\midrule

\multirow[t]{4}{0.19\textwidth}{\raggedright\textbf{Distribute governance through mutual oversight rather than single-actor control}} &
Give companion-AI users collective voice and meaningful influence. &
Users should be able to make their needs visible through feedback, reporting, and collective advocacy, rather than being treated as marginal users whose relationships can be disregarded. &
W1 S2 \\

& Verify age or eligibility without disclosing identity data to the platform. &
An external intermediary could confirm eligibility, pass only a minimal result such as whether a user is over 18, and delete verification records after use. &
W2 S2 \\

& Match decision-making power with responsibility, while keeping user control central for intimate data and access. &
Platforms should not retain unilateral control while disclaiming responsibility. Users should have meaningful control over their own data and permissions, alongside responsibilities that correspond to the control they hold. &
W2/W3 S2 \\

& Set enforceable safety floors beyond individual platforms and use independent infrastructure where appropriate. &
Participants called for clearer legal frameworks and higher-level safety boundaries that constrain platform discretion. They also proposed trusted intermediaries for functions such as age verification, so sensitive identity data need not flow directly to platforms. &
W1 S1/S2; W2 S2; W3 S1 \\

& Enable users, platforms, regulators, and third parties to check one another. &
Governance should not flow in one direction: users can report platforms, independent actors can review practice, and regulators can intervene when platform incentives conflict with user wellbeing. &
W3 S1 \\
\bottomrule
\end{tabular}
\end{table*} 
\end{document}